\documentclass[aps,prl,reprint,superscriptaddress,nobibnotes,nofootinbib,longbibliography,floatfix]{revtex4-2}
\usepackage[T1]{fontenc}

\usepackage{amsmath,amssymb,mathtools,amsthm}
\usepackage{mathrsfs}
\usepackage{microtype}
\usepackage{tikz}
\usepackage{pgfplots}
\pgfplotsset{compat=1.18}

\newcommand{\mc}{\mathcal}
\newcommand{\mb}{\mathbb}
\newcommand{\C}{\mathbb C}

\newcommand{\F}{\mathbb F_5}
\DeclareMathOperator{\Tr}{Tr}
\DeclareMathOperator{\Sym}{Sym}

\newcommand{\Smin}{S_{\min}}
\newcommand{\T}{\mathsf T}
\newcommand{\ket}[1]{\lvert #1\rangle}
\newcommand{\bra}[1]{\langle #1\rvert}
\newcommand{\code}[1]{\texttt{#1}}
\newcommand{\Cd}{\mathscr C}           % the code space

\usetikzlibrary{arrows.meta}
\definecolor{qink}{HTML}{1F2937}
\definecolor{qframe}{HTML}{B4BCC8}
\definecolor{qmuted}{HTML}{5B6472}
\definecolor{qorange}{HTML}{BF7309}
\definecolor{qorangefill}{HTML}{F7DFB5}
\definecolor{qteal}{HTML}{178F80}
\definecolor{qtealfill}{HTML}{C9E9E3}
\tikzset{
  stage/.style={draw=qframe,line width=0.8pt,rounded corners=3pt},
  stitle/.style={font=\sffamily\small,text=qink},
  flow/.style={draw=qink,line width=1pt,-{Triangle[length=2.4mm,width=2.1mm]}},
  sgate/.style={rounded corners=2.5pt,line width=1pt,minimum width=11.5mm,minimum height=8mm,text=qink},
  stag/.style={draw=qframe,line width=0.6pt,rounded corners=2pt,inner xsep=5pt,inner ysep=2.6pt,
               font=\sffamily\footnotesize,text=qmuted},
}

\usepackage{hyperref}
\definecolor{darkred}  {rgb}{0.5,0,0}
\definecolor{darkblue} {rgb}{0,0,0.5}
\definecolor{darkgreen}{rgb}{0,0.5,0}
\hypersetup{
  colorlinks = true,
  urlcolor  = blue,         % color of external links
  linkcolor = darkblue,     % color of internal links
  citecolor = darkgreen,    % color of links to bibliography
  filecolor = darkred       % color of file links
}

\newtheorem{theorem}{Theorem}
\newtheorem{lemma}{Lemma}

\newtheorem{proposition}{Proposition}

\begin{document}
\title{Low dimensional constructions to superadditivity of classical communication over quantum channels}

\author{Hao-Chung Cheng}
\affiliation{Department of Electrical Engineering, National Taiwan University, Taipei 10617, Taiwan}
\affiliation{Physics/Mathematics Division, National Center for Theoretical Sciences, Taiwan}
\affiliation{Hon Hai (Foxconn) Quantum Computing Center, Taiwan}

\author{Benjamin Lovitz}
\affiliation{Department of Computer Science and Software Engineering, Concordia University, Montreal, Canada}

\author{Peixue Wu}
\email[Contact author: ]{wpeixue@syr.edu}
\affiliation{Department of Mathematics, Syracuse University, Syracuse, New York, USA}
\affiliation{Institute for Quantum and Information Science, Syracuse University, Syracuse, New York, USA}

\begin{abstract}
We present an explicit quantum channel on five qubits for which entangling the inputs increases the rate of classical communication. The construction modifies the recent framework based on quantum error correcting codes and relies on improved one-copy and two-copy estimates. 

The construction uses a 25-dimensional code in a 150-dimensional space and matching unitary errors. For the one-copy estimate, we apply a semidefinite programming relaxation. For the two-copy estimate, instead of the standard maximally entangled state, we introduce phases into the maximally entangled state and optimize the phases.
\end{abstract}
\maketitle

\emph{Introduction.---}
A fundamental question in quantum information is whether entangling the inputs to independent uses of a quantum channel can increase the rate of classical communication. For a quantum channel $\Phi$, its one-shot Holevo information $\chi_{\max}(\Phi)$ is the optimal asymptotic rate achievable with product-state codewords and collective decoding~\cite{Holevo1998,SchumacherWestmoreland1997}. Allowing entangled codewords gives the classical capacity
\begin{equation}
    \mathcal C(\Phi)
    = \lim_{N\rightarrow \infty}\frac{1}{N}\chi_{\max}(\Phi^{\otimes N}).
\end{equation}
The additivity problem asks whether there exists a channel for which $\mathcal C(\Phi)>\chi_{\max}(\Phi)$.

Additivity, $\mc C(\Phi)=\chi_{\max}(\Phi)$, was long expected to hold for all channels. It was supported by analytical and numerical studies~\cite{AmosovHolevoWerner2000,KingRuskai2001,OsawaNagaoka2001} and proved for several important classes of channels~\cite{Shor2002,King2002,King2003,TangZhuBaiWang2026,Fang2026,OAI}, including all qubit-to-qubit channels~\cite{Kitamura2026,Wu2026}. Hastings' landmark result~\cite{Hastings2009}, however, established the \emph{existence} of channels with $\mc C(\Phi)>\chi_{\max}(\Phi)$. His probabilistic argument uses the minimum output entropy $\Smin(\Phi)=\min_\rho S(\Phi(\rho))$ and its connection with the Holevo information due to Shor~\cite{Shor2004,Shor2004Erratum}; see also~\cite{BelinschiCollinsNechita2016}. Deterministic examples were constructed only recently~\cite{ChengLovitzWu2026,shou2026,ZhenChenWang2026}, and they require enormous systems: of the order of $10^{24}$ input qubits in~\cite{ChengLovitzWu2026,shou2026}, and about $3.8\times10^{7}$ in~\cite{ZhenChenWang2026}. A recent framework based on quantum error correcting codes~\cite{Wu2026code} reduced the size to 50 qubits for the minimum output entropy, with a gain of the order $10^{-8}$. So a major problem is: 
\begin{center}
    \textit{how small can a channel with $\mc C(\Phi)>\chi_{\max}(\Phi)$ be?}
\end{center}

% ---- Fig. 1: the channel Phi from A to B and the labels of the basis states (two columns)
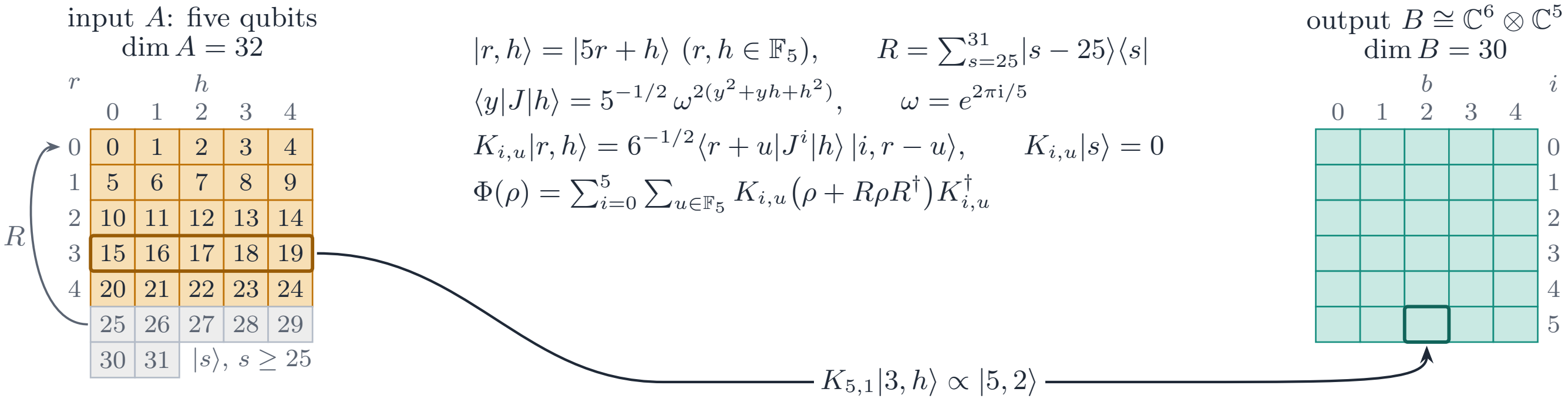
\begin{figure*}[t]
\centering
\begin{tikzpicture}[x=1cm,y=1cm,font=\small,
  cellA/.style={draw=qorange,fill=qorangefill,line width=0.5pt},
  cellS/.style={draw=qframe,fill=black!7,line width=0.5pt},
  cellB/.style={draw=qteal,fill=qtealfill,line width=0.5pt},
  lab/.style={text=qmuted,inner sep=0pt,font=\footnotesize}]
 \def\cw{0.5}\def\ch{0.4}
 % ---------------- input A: the 32 basis states |n> of five qubits, arranged by n = 5r+h
 \begin{scope}[xshift=0.75cm]
  \foreach \n in {0,...,24}{
    \pgfmathtruncatemacro{\rr}{\n/5}\pgfmathtruncatemacro{\hh}{\n-5*\rr}
    \draw[cellA] (\hh*\cw,-\rr*\ch) rectangle ++(\cw,-\ch);
    \node[inner sep=0pt,text=qink,font=\footnotesize] at ({(\hh+0.5)*\cw},{-(\rr+0.5)*\ch}) {\n};}
  \foreach \n in {25,...,31}{
    \pgfmathtruncatemacro{\rr}{\n/5}\pgfmathtruncatemacro{\hh}{\n-5*\rr}
    \draw[cellS] (\hh*\cw,-\rr*\ch) rectangle ++(\cw,-\ch);
    \node[inner sep=0pt,text=qmuted,font=\footnotesize] at ({(\hh+0.5)*\cw},{-(\rr+0.5)*\ch}) {\n};}
  \foreach \k in {0,...,4}{
    \node[lab] at ({(\k+0.5)*\cw},0.2) {$\k$};
    \node[lab] at (-0.18,{-(\k+0.5)*\ch}) {$\k$};}
  \node[lab] at (2.5*\cw,0.52) {$h$};
  \node[lab] at (-0.18,0.52) {$r$};
  \node[text=qmuted,anchor=west,font=\footnotesize] at (2.05*\cw,-6.5*\ch) {$\ket s$, $s\ge25$};
  \draw[qmuted,line width=0.7pt,-{Stealth[length=1.6mm]}] (-0.03,-5.5*\ch) .. controls (-0.8,-5.5*\ch) and (-0.8,-0.5*\ch) .. (-0.34,-0.5*\ch);
  \node[text=qmuted] at (-0.86,-3*\ch) {$R$};
  \draw[qorange!80!black,line width=1.1pt,rounded corners=1pt] (0,-3*\ch) rectangle (5*\cw,-4*\ch);
  \node[text=qink,align=center] at (2.5*\cw-0.1,1.1) {input $A$: five qubits\\[-1pt]$\dim A=32$};
 \end{scope}
 % ---------------- output B: the 30 basis states |i,b>
 \begin{scope}[xshift=14.55cm]
  \foreach \i in {0,...,5}{\foreach \b in {0,...,4}{\draw[cellB] (\b*\cw,-\i*\ch) rectangle ++(\cw,-\ch);}}
  \foreach \k in {0,...,4}{\node[lab] at ({(\k+0.5)*\cw},0.2) {$\k$};}
  \foreach \k in {0,...,5}{\node[lab] at ({5*\cw+0.18},{-(\k+0.5)*\ch}) {$\k$};}
  \node[lab] at (2.5*\cw,0.52) {$b$};
  \node[lab] at ({5*\cw+0.18},0.52) {$i$};
  \draw[qteal!70!black,line width=1.1pt,rounded corners=1pt] (2*\cw,-5*\ch) rectangle (3*\cw,-6*\ch);
  \node[text=qink,align=center] at (2.5*\cw+0.1,1.1) {output $B\cong\C^6\otimes\C^5$\\[-1pt]$\dim B=30$};
 \end{scope}
 % ---------------- the definition of Phi
 \node[text=qink,align=left,anchor=north] at (8.95,1.2) {%
  $\ket{r,h}=\ket{5r+h}$ $(r,h\in\F)$,\qquad $R=\sum_{s=25}^{31}\ket{s-25}\bra s$\\[3pt]
  $\bra yJ\ket h=5^{-1/2}\,\omega^{2(y^2+yh+h^2)}$,\qquad $\omega=e^{2\pi\mathrm i/5}$\\[3pt]
  $K_{i,u}\ket{r,h}=6^{-1/2}\bra{r+u}J^i\ket h\,\ket{i,r-u}$,\qquad $K_{i,u}\ket s=0$\\[3pt]
  $\Phi(\rho)=\sum_{i=0}^5\sum_{u\in\F}K_{i,u}\bigl(\rho+R\rho R^\dagger\bigr)K_{i,u}^\dagger$};
 % ---------------- the example K_{5,1}: |3,h> -> |5,2>
 \draw[qink,line width=0.8pt,-{Stealth[length=2mm]}] (0.75+5*\cw+0.05,-3.5*\ch) .. controls (5.0,-3.5*\ch) and (5.6,-2.85) .. (7.2,-2.85)
   -- (13.2,-2.85) .. controls (15.0,-2.85) and (14.55+2.5*\cw,-2.85) .. (14.55+2.5*\cw,-6*\ch-0.04);
 \node[text=qink,fill=white,inner sep=2pt] at (10.2,-2.85) {$K_{5,1}\ket{3,h}\propto\ket{5,2}$};
\end{tikzpicture}
\caption{The input $A$ and the output $B$ of the channel $\Phi$. The basis state $\ket n$ of the five qubits with $n=5r+h\le24$ is labeled as $\ket{r,h}$, $r,h\in\F$, and the seven states $\ket s$, $25\le s\le31$, carry no label. The basis states of $B$ are labeled as $\ket{i,b}$, $0\le i\le5$, $b\in\F$.}
\label{fig:definition}
\end{figure*}

In this Letter, we present an explicit channel $\Phi:M_{2^5}\to M_{30}$, from five qubits to a system of dimension 30, with $\mc C(\Phi)>\chi_{\max}(\Phi)$, where $M_n$ denotes the complex $n\times n$ matrices. The channel is obtained by modifying the framework of~\cite{Wu2026code}, and the proof relies on improved one-copy and two-copy estimates. Now we specify the channel, see Fig.~\ref{fig:definition}. Let $\omega=e^{2\pi\mathrm i/5}$, let $\F=\{0,\ldots,4\}$ be the integers modulo 5, and let $J$ be a $5\times5$ unitary matrix with the entries
\begin{equation}
 \bra yJ\ket h=\frac1{\sqrt5}\,\omega^{2(y^2+yh+h^2)},\quad y,h\in\F .
 \label{eq:J}
\end{equation}
It satisfies $J^3\ket h=\ket{-h}$, so that $J^6=\mb I$~\cite{Supplement}. We write the basis for $\mb C^{2^5}$ as  $\ket{r,h}$, $r,h\in\F$, for the first 25 basis state of five qubits (we call these 25 states carry labels), and $\ket s$, $25\le s\le31$, as the remaining basis state (we call these seven states carry no label). Denote $$R=\sum_{s=25}^{31}\ket{s-25}\bra s,$$ 
which relabels them by the first seven labeled ones. We denote $\ket{i,b}$, $0\le i\le5$, $b\in\F$, for the basis of the output space $\mb C^{30} \cong\C^6\otimes\C^5$. Define the operators
\begin{equation}
 K_{i,u}=\frac1{\sqrt6}\sum_{r,h\in\F}\bra{r+u}J^i\ket h\;\ket{i,r-u}\bra{r,h},
 \label{eq:kraus}
\end{equation}
where $0\le i\le5$, $u\in\F$, and labels are computed modulo 5, the channel is
\begin{equation}
 \Phi(\rho)=\sum_{i=0}^5\sum_{u\in\F}K_{i,u}\bigl(\rho+R\rho R^\dagger\bigr)K_{i,u}^\dagger .
 \label{eq:Phi}
\end{equation}
Thus $\Phi$ has the 60 Kraus operators $K_{i,u}$ and $K_{i,u}R$. The former act on the 25 labeled basis states, and the latter on the other seven.

Denote the von Neumann entropy (with natural log) as $S(\rho)=-\Tr\rho\ln\rho$, and rates in bits are obtained after division by $\ln2$. Our main result is as follows:

\begin{theorem}\label{thm:main}
The channel $\Phi$ in \eqref{eq:Phi} satisfies
\begin{align}
 2\,\Smin(\Phi)-\Smin(\Phi\otimes\Phi)
 &=\chi_{\max}(\Phi\otimes\Phi)-2\,\chi_{\max}(\Phi)\notag\\
 &>0.001140 .
 \label{eq:main}
\end{align}
Moreover, in bits per channel use,
\begin{align}
 \frac{\chi_{\max}(\Phi)}{\ln2}<1.160142
 <\tfrac12\log_25\le\frac{\mc C(\Phi)}{\ln2}.
 \label{eq:rate}
\end{align}
\end{theorem}

% Fig. 2 (block scheme): its source is on page 2, so that it floats to the top of page 3.
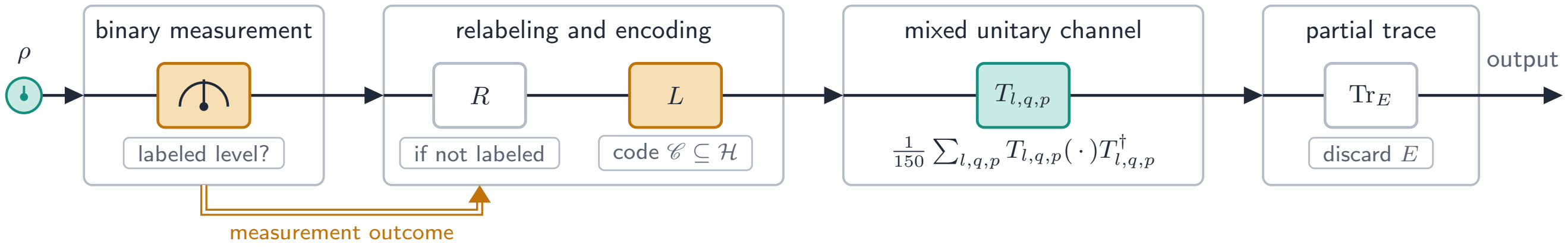
\begin{figure*}[t]
\centering
\resizebox{0.97\textwidth}{!}{%
 \begin{tikzpicture}[x=1cm,y=1cm]
  % the four stages
  \draw[stage] (1.05,-1.12) rectangle (4.05,1.12);
  \draw[stage] (4.80,-1.12) rectangle (9.80,1.12);
  \draw[stage] (10.55,-1.12) rectangle (15.05,1.12);
  \draw[stage] (15.80,-1.12) rectangle (18.50,1.12);
  \node[stitle] at (2.55,0.80) {binary measurement};
  \node[stitle] at (7.30,0.80) {relabeling and encoding};
  \node[stitle] at (12.80,0.80) {mixed unitary channel};
  \node[stitle] at (17.15,0.80) {partial trace};
  % the path of the quantum state
  \draw[flow] (0.50,0)--(1.05,0);
  \draw[flow] (1.05,0)--(4.80,0);
  \draw[flow] (4.80,0)--(10.55,0);
  \draw[flow] (10.55,0)--(15.80,0);
  \draw[flow] (15.80,0)--(19.55,0);
  \node[circle,draw=qteal,fill=qtealfill,line width=0.9pt,minimum size=4.4mm,inner sep=0pt] at (0.30,0) {};
  \fill[qteal] (0.30,-0.02) circle (0.5mm); \draw[qteal,line width=0.8pt] (0.30,-0.02)--(0.30,0.12);
  \node[text=qink] at (0.30,0.50) {$\rho$};
  \node[stitle,text=qmuted] at (19.05,0.42) {output};
  % test of the labeled levels
  \node[sgate,draw=qorange,fill=qorangefill] at (2.55,0) {};
  \draw[qink,line width=0.9pt] (2.25,-0.14) arc (180:0:0.30);
  \draw[qink,line width=0.9pt] (2.55,-0.14)--(2.55,0.20); \fill[qink] (2.55,-0.14) circle (0.55mm);
  \node[stag] at (2.55,-0.72) {labeled level?};
  % relabeling of the seven other levels, and the encoder
  \node[sgate,draw=qframe,fill=white] at (6.00,0) {$R$};
  \node[stag] at (6.00,-0.72) {if not labeled};
  \node[sgate,draw=qorange,fill=qorangefill] at (8.45,0) {$L$};
  \node[stag] at (8.45,-0.72) {code $\Cd\subseteq\mc H$};
  % the errors
  \node[sgate,draw=qteal,fill=qtealfill] at (12.80,0) {$T_{l,q,p}$};
  \node[text=qink] at (12.80,-0.70) {\small$\frac1{150}\sum_{l,q,p}T_{l,q,p}(\,\cdot\,)T_{l,q,p}^\dagger$};
  % the system E is discarded
  \node[sgate,draw=qframe,fill=white] at (17.15,0) {$\Tr_E$};
  \node[stag] at (17.15,-0.72) {discard $E$};
  % classical outcome
  \draw[qorange,line width=0.7pt,double,double distance=1.1pt] (2.55,-1.12)--(2.55,-1.46)--(6.00,-1.46)--(6.00,-1.30);
  \fill[qorange] (6.00,-1.12)--(5.86,-1.34)--(6.14,-1.34)--cycle;
  \node[font=\sffamily\footnotesize,text=qorange] at (4.275,-1.72) {measurement outcome};
 \end{tikzpicture}%
}
\caption{Structure of the channel $\Phi$ in \eqref{eq:Phi}. A binary measurement tests whether the input of five qubits is supported on the 25 labeled basis states. If not, the seven other basis states are relabeled by $R$. The isometry $L$ in \eqref{eq:code} encodes the labeled levels into the code space $\Cd\subseteq\mc H$. The 150 unitary errors $T_{l,q,p}$ in \eqref{eq:unitary-errors} occur with equal probabilities, and the system $E$, which they leave in the maximally mixed state, is discarded.}
\label{fig:channel}
\end{figure*}

\emph{Overview of the technical contributions.---}
The proof of Theorem~\ref{thm:main} has three ingredients.

\emph{(i) Code construction.} The channel has an exact reformulation in the framework of~\cite{Wu2026code}, with a code of dimension 25 and 150 unitary errors. Interestingly, the small-defect criterion of~\cite{Wu2026code} is insufficient for this example, and we give a different sufficient condition for nonadditivity in terms of how errors act on a code (Proposition~\ref{prop:criterion}).

\emph{(ii) One-copy estimate.} A polynomial entropy inequality in four spectral moments and a semidefinite programming (SDP) relaxation with a positive-partial-transpose constraint give a lower bound on the global minimum output entropy. Such relaxations are complete for every code (Proposition~\ref{prop:sdp}). Our bound is proved by a feasible solution of the dual SDP, which is checked in integer arithmetic; the deduction of Theorem~\ref{thm:main} from this bound is formalized in Lean~\cite{Repository}.

\emph{(iii) Two-copy estimate.} For our channel, the standard maximally entangled state $\frac1{\sqrt n}\sum_{k=0}^{n-1}\ket k\otimes\ket k$ does not suffice to establish nonadditivity. Instead, we introduce phases into the maximally entangled state, $\frac1n\sum_{k,l=0}^{n-1}e^{\mathrm i\theta_{kl}}\ket k\otimes\ket l$, where the matrix $n^{-1/2}(e^{\mathrm i\theta_{kl}})$ is unitary, and optimize the phases $\theta_{kl}$ to obtain nonadditivity.

\emph{Structure of the channel.---}
The channel $\Phi$ describes unitary errors on a quantum error correcting code, as in~\cite{Wu2026code}, see Fig.~\ref{fig:channel}. The physical space is $\mc H=\C^6\otimes\C^5\otimes\C^5$, of dimension 150. It consists of a six-level register, called the flag, and of two five-level systems $B$ and $E$, with the basis $\ket i\otimes\ket b\otimes\ket u$. The code space $\Cd\subseteq\mc H$ is spanned by the 25 orthonormal vectors
\begin{equation}
 L\ket{r,h}=\frac1{\sqrt6}\sum_{i=0}^{5}\ket i\otimes\sum_{y\in\F}\bra yJ^i\ket h\;\ket{2r-y}\otimes\ket{y-r} ,
 \label{eq:code}
\end{equation}
$r,h\in\F$. Thus $\dim\Cd=25$, the rate of the code is $25/150=1/6$, and the isometry $L$ encodes the labeled levels of the five qubits, whose span we identify with $\C^5\otimes\C^5$. In other words, a codeword is a vector $\ket+\otimes x$, with $\ket+=6^{-1/2}\sum_i\ket i$, followed by the gate $J^i$ on the second system, controlled by the flag $i$, and by two controlled subtractions modulo 5. The errors are the 150 unitaries
\begin{equation}
 T_{l,q,p}=Z_6^{l}\otimes\mb I_B\otimes W_E(q,p),\quad 0\le l<6,\quad q,p\in\F,
 \label{eq:unitary-errors}
\end{equation}
which occur with equal probabilities. Here $Z_6\ket j=e^{2\pi\mathrm ij/6}\ket j$, and
\begin{equation}
 W(q,p)\ket z=\omega^{p(z+q/2)}\ket{z+q}
 \label{eq:weyl}
\end{equation}
are the Weyl operators, with $1/2=3$ in $\F$. The powers of $Z_6$ dephase the flag, and the Weyl operators depolarize $E$. Hence, for every operator $X$ on $\mc H$,
\begin{equation}
 \frac1{150}\sum_{l,q,p}T_{l,q,p}XT_{l,q,p}^\dagger=\sum_{i,u}E_{i,u}XE_{i,u}^\dagger\otimes\frac{\mb I_E}5
 \label{eq:errors}
\end{equation}
with $E_{i,u}=\ket i\bra i\otimes\mb I_B\otimes\bra u_E$: the errors read the flag and lose $E$. Since $E_{i,u}L$ is the operator $K_{i,u}$ in \eqref{eq:kraus}, a codeword $X=L\rho L^\dagger$ is mapped to $\mc N(\rho)\otimes\mb I_E/5$, where $\mc N$ is the restriction of $\Phi$ to the labeled levels, with the Kraus operators $K_{i,u}$. Thus $\Phi$ is the action of the errors on the code, without the maximally mixed system $E$. Since $R$ maps the other seven levels to labeled ones, $\Phi^{\otimes N}$ and $\mc N^{\otimes N}$ have the same output states for every $N$, also for entangled inputs.

Writing $L=6^{-1/2}\sum_i\ket i\otimes U_i$ with the six unitaries
\begin{equation}
 U_i\ket{r,h}=\sum_{y\in\F}\bra yJ^i\ket h\;\ket{2r-y}_B\otimes\ket{y-r}_E ,
 \label{eq:Ut}
\end{equation}
we obtain
\begin{equation}
 \mc N(\rho)=\frac16\sum_{i=0}^5\ket i\bra i\otimes\Tr_E\bigl(U_i\,\rho\,U_i^\dagger\bigr).
 \label{eq:channel}
\end{equation}
In words, the channel applies one of six Clifford circuits to two five-level systems, discards one system, and reports the circuit choice. Indeed, $J$ is a Fourier transform between two quadratic phase gates, hence a Clifford gate~\cite{Gross2006}. The six circuits are fixed by \eqref{eq:J}, and no random choice enters the construction. Each $U_i$ splits the input into a retained system $B$ and a discarded system $E$, and the sender does not know which of the six splittings occurs. A sender who knew the flag $i$ could transmit a five-valued symbol $b$ perfectly with the input $U_i^\dagger\ket{b,0}$. With $i$ unknown, one input must work across six splittings. With two copies of the channel, the sender can let the flags determine \emph{which} combination of two symbols the receiver reads, and we show that one five-valued linear function of the message always survives.

Nonadditivity of such a channel follows from two estimates. For one copy, the mixture of the error images should have large entropy for \emph{every} codeword. For two copies, it suffices that the error images of \emph{one} entangled codeword span a small space. Let $L:\C^k\to\mc H$ be an isometric encoder, and let $E_\alpha:\mc H\to\C^D$ be the Kraus operators of the noise. The channel $\mc M$ on the logical input has the Kraus operators $K_\alpha=E_\alpha L$. For a unit vector $x$ and a unitary $V$ on $\C^k$ define
\begin{align}
 G_x&=\bigl[\langle K_\alpha x,K_\beta x\rangle\bigr]_{\alpha,\beta},
 \label{eq:gram}\\
 R(V)&=\dim\operatorname{span}\bigl\{K_\beta VK_\alpha^{\T}\bigr\}_{\alpha,\beta},
 \label{eq:rank}
\end{align}
where the transpose refers to fixed bases.

\begin{proposition}[Nonadditivity criterion]\label{prop:criterion}
Let $f$ be a real polynomial with $f(0)=0$ and $f(t)\le-t\ln t$ for all positive eigenvalues $t$ of the matrices $G_x$. Suppose that
\begin{align}
 &\Tr f(G_x)\ge\ell &&\text{for every unit vector }x,\label{eq:one-test}\\
 &R(V)\le R &&\text{for one unitary }V.\label{eq:two-test}
\end{align}
Then $\Smin(\mc M)\ge\ell$ and $\Smin(\mc M\otimes\mc M)\le\ln R$. Suppose moreover that finitely many unitaries $D_g$ on $\C^k$ and $Y_g$ on $\C^D$ satisfy, for every state $\rho$,
\begin{equation}
\begin{aligned}
 \mc M(D_g\rho D_g^\dagger)&=Y_g\,\mc M(\rho)\,Y_g^\dagger,\\
 \mathbb E_g\,\mc M(D_g\rho D_g^\dagger)&=\mb I_D/D,
\end{aligned}
 \label{eq:twirl}
\end{equation}
where $\mathbb E_g$ is the average over $g$. Then, for every $N$,
\begin{equation}
 \chi_{\max}(\mc M^{\otimes N})=N\ln D-\Smin(\mc M^{\otimes N}),
 \label{eq:reduction}
\end{equation}
so the two gaps in \eqref{eq:main} coincide for $\mc M$ and are at least $2\ell-\ln R$. In particular, $2\ell>\ln R$ implies $\mc C(\mc M)>\chi_{\max}(\mc M)$.
\end{proposition}

\begin{proof}
Let $A_x$ be the matrix with the columns $K_\alpha x$. Then $A_x^\dagger A_x=G_x$ and $A_xA_x^\dagger=\mc M(\ket x\bra x)$ have the same positive eigenvalues. Hence $S(\mc M(\ket x\bra x))\ge\Tr f(G_x)\ge\ell$, and concavity extends this bound to mixed inputs. For two copies, take the maximally entangled state
\begin{equation}
 \ket{\Omega_V}=\frac1{\sqrt k}\sum_{a=1}^k\ket a\otimes V\ket a .
 \label{eq:twisted}
\end{equation}
Identify $\ket u\otimes\ket v$ with the matrix $vu^{\T}$. Then $(K_\alpha\otimes K_\beta)\ket{\Omega_V}$ becomes $K_\beta VK_\alpha^{\T}/\sqrt k$. The output is the sum of the projections onto these vectors, so its rank is $R(V)$ and its entropy is at most $\ln R$. Finally, $\chi_{\max}(\mc M^{\otimes N})\le N\ln D-\Smin(\mc M^{\otimes N})$, and the unitaries $D_g$, applied independently to the $N$ inputs of a minimizer, give an ensemble which attains this bound by \eqref{eq:twirl}.
\end{proof}

For $\mc N$ we have $k=25$ and $D=30$. For a unit vector $x$ in $N$ copies of $\C^5\otimes\C^5$ and flags $i_1,\ldots,i_N$ let $\sigma_{i_1\cdots i_N}(x)$ be the state of the retained systems after $U_{i_1}\otimes\cdots\otimes U_{i_N}$, and let $s_N$ be the minimum over $x$ of the average of its entropy over the $6^N$ flags. In particular, $s_1=\min_x\frac16\sum_iS(\sigma_i(x))$. The flags contribute $\ln6$ each, hence $\Smin(\Phi^{\otimes N})=N\ln6+s_N$. The condition \eqref{eq:twirl} holds with the Weyl operators \eqref{eq:weyl} on the first input system. Indeed, $J^i$ acts on the other system, and the subtractions give
\begin{equation}
 U_i\bigl(W(q,p)\otimes\mb I\bigr)U_i^\dagger=W(2q,p)\otimes W(-q,p)
 \label{eq:covariance}
\end{equation}
for every $i$. The average over the 25 pairs $(q,p)$ depolarizes $B$ for every flag. Consequently $\chi_{\max}(\Phi^{\otimes N})=N\ln5-s_N$, both sides of \eqref{eq:main} are equal to $2s_1-s_2$, and Theorem~\ref{thm:main} follows from a one-copy estimate and a two-copy estimate,
\begin{equation}
 s_1>\tfrac12\ln5,\qquad s_2\le\ln5 .
 \label{eq:two-bounds}
\end{equation}

\emph{One-copy estimate.---}
We prove the first inequality in \eqref{eq:two-bounds}, that is, \eqref{eq:one-test} for $\mc N$ with $\ell>\ln6+\frac12\ln5$. In~\cite{Wu2026code}, an input of $\mc H$ which fails a membership test for the code is replaced by the maximally mixed state. For our code and the errors \eqref{eq:unitary-errors}, this channel has the same two gaps as $\Phi$~\cite{Supplement}. However, the criterion of~\cite{Wu2026code} requires a Knill--Laflamme defect $C(P)\le1$ of the projection $P=LL^\dagger$ onto the code, whereas here $C(P)^2\ge200$~\cite{Supplement}. In fact, no purity bound suffices. For $x=\ket{0,0}$, two of the six retained states are pure and four are maximally mixed, so a purity bound gives at most $s_1\ge\ln(15/7)$, which is less than $\frac12\ln5$. We therefore use higher moments.

For a state $\sigma$ let
\begin{equation}
 g(\sigma)=\sum_{k=2}^5a_k\Tr\sigma^k
 \label{eq:G}
\end{equation}
with $a_2=10.3384$, $a_3=-18.289$, $a_4=17.5592$ and $a_5=-6.5336$. All terminating decimals in the proofs are exact rational numbers. The scalar inequality behind our bound is
\begin{equation}
 h(z):=3.075-\sum_{k=2}^5a_kz^{k-1}\le-\ln z\quad(0<z\le1).
 \label{eq:scalar}
\end{equation}
It follows by bounding the two interior maxima of $h(z)+\ln z$~\cite{Supplement}. Multiplying by $z$ and summing over the positive eigenvalues of $\sigma$ gives $S(\sigma)\ge3.075-g(\sigma)$ in any dimension. The positive eigenvalues of $G_x$ are those of the six matrices $\sigma_i(x)/6$. In Proposition~\ref{prop:criterion} we therefore take $f(t)=t\,[\ln6+h(6t)]$, for which $\Tr f(G_x)=\ln6+3.075-\frac16\sum_ig(\sigma_i(x))$.

For every code and every polynomial $f$, a bound of the form \eqref{eq:one-test} can be obtained from an SDP relaxation. Let $f$ have degree $r$. Each entry of $G_x$ is the expectation of $L^\dagger E_\alpha^\dagger E_\beta L$ in $x$, where $PE_\alpha^\dagger E_\beta P$ are the operators of the Knill--Laflamme conditions~\cite{KnillLaflamme1997}. Hence there is a Hermitian operator $F$ on $\Sym^r(\C^k)$ with $\Tr f(G_x)=\bra{x^{\otimes r}}F\ket{x^{\otimes r}}$ for every unit vector $x$~\cite{Supplement}. Relaxing the projections onto $x^{\otimes n}$, $n\ge r$, to all states on $\Sym^n(\C^k)$ with a positive partial transpose gives the SDP~\cite{DohertyParriloSpedalieri2004}
\begin{equation}
\begin{aligned}
 \ell_n=\min\ &\Tr(F_nX)\\
 \text{subject to}\ \ &X\ge0,\quad\Tr X=1,\quad\Gamma_n(X)\ge0,
\end{aligned}
 \label{eq:primal}
\end{equation}
where $F_n$ is the compression of $F\otimes\mb I^{\otimes(n-r)}$ to $\Sym^n(\C^k)$, and $\Gamma_n$ is the partial transpose of the first tensor factor after the inclusion of $\Sym^n(\C^k)$ into $\C^k\otimes\Sym^{n-1}(\C^k)$.

\begin{proposition}[SDP relaxation]\label{prop:sdp}
For every $n\ge r$,
\begin{equation}
 \ell_n\le\min_{\|x\|=1}\Tr f(G_x)\le\ell_n+\frac{4kr}{n}\,\|F\| .
 \label{eq:complete}
\end{equation}
Here $\|F\|$ is the operator norm. Moreover, $\ell_n\ge\ell$ if and only if there is an operator $Y\ge0$ on $\C^k\otimes\Sym^{n-1}(\C^k)$ with
\begin{equation}
 F_n-\ell\,\mb I\ge\Gamma_n^*(Y).
 \label{eq:dual}
\end{equation}
\end{proposition}

The second inequality in \eqref{eq:complete} follows from the quantum de Finetti theorem for symmetric states~\cite{ChristandlKoenigMitchisonRenner2007}, and a pair $(\ell,Y)$ in \eqref{eq:dual} is a feasible solution of the dual SDP, which gives a sum-of-squares representation of $\Tr f(G_x)-\ell$~\cite{Supplement}. Hence, for every code and every polynomial $f$, a strict inequality in \eqref{eq:one-test} can be proved in this way at some level $n$.

For the polynomial $f$ chosen above, $r=5$ and $F=(\ln6+3.075)\,\mb I-M$, where $M$ is a Hermitian operator on $\Sym^5(\C^{25})$, a space of dimension $118\,755$, with
\begin{equation}
 \bra{x^{\otimes5}}M\ket{x^{\otimes5}}=\frac16\sum_{i=0}^5g\bigl(\sigma_i(x)\bigr).
 \label{eq:lift}
\end{equation}
It is built from cyclic permutations of the five retained systems, which represent $\Tr\sigma^k$~\cite{Supplement}. We use the lowest level $n=5$ of \eqref{eq:primal} and write $\Gamma=\Gamma_5$.

\begin{lemma}[SDP bound]\label{lem:sdpbound}
The value of the SDP
\begin{equation}
 \max\bigl\{\Tr(MX):\ X\ge0,\ \Tr X=1,\ \Gamma(X)\ge0\bigr\}
 \label{eq:sdp}
\end{equation}
is at most $2.269711$. In particular, the right-hand side of \eqref{eq:lift} is at most $2.269711$ for every unit vector $x\in\C^5\otimes\C^5$.
\end{lemma}

Thus \eqref{eq:one-test} holds with $\ell=\ln6+0.805289$, that is, $s_1\ge3.075-2.269711=0.805289>\frac12\ln5$.

The lemma is proved by a feasible solution of the dual SDP, that is, by an operator $Y\ge0$ with
\begin{equation}
 M+\Gamma^*(Y)\le2.269711\,\mb I .
 \label{eq:dualsol}
\end{equation}
The SDP is invariant under the common Weyl displacements of the five tensor factors, because each $U_i$ is a Clifford gate. Hence $Y$ can be chosen invariant, and \eqref{eq:dualsol} splits into 625 blocks of the dimensions 195 and 190. Our $Y$ is built from Gram matrices with dyadic rational entries, so $Y\ge0$ holds by construction, and the 625 matrix inequalities are verified in integer arithmetic with explicit bounds for all rounding errors~\cite{Supplement,Repository}. Numerically, this level is almost exact, since a product vector gives $2.26968$ in \eqref{eq:lift}, whereas without the constraint $\Gamma(X)\ge0$ the bound would be $3.71$~\cite{Supplement}.

\emph{Two-copy estimate.---}
For the second inequality in \eqref{eq:two-bounds} we use \eqref{eq:two-test}. Suppose that a flag selects one of $m$ splittings $U_i$ of the logical input into a retained system of dimension $d$ and a discarded system $E$, as in \eqref{eq:channel}; here $m=6$ and $d=5$. Fix a \emph{single} $V$, and for each pair of flags $i,j$ seek a unitary $A$ with
\begin{equation}
\begin{aligned}
 U_iAU_i^\dagger&=a\otimes\mb I_E,\\
 U_jV\bar AV^\dagger U_j^\dagger&=b\otimes\mb I_E,
\end{aligned}
 \label{eq:survival}
\end{equation}
where $a$ has $d$ distinct eigenvalues. Since $A\otimes V\bar AV^\dagger$ fixes $\ket{\Omega_V}$, the two retained systems are supported on the eigenspace of $a\otimes b$ with the eigenvalue one. Its dimension is $d$, because the spectra of $a$ and $b$ are complex conjugates. Thus $R(V)\le m^2d$, which explains the threshold $\ell>\ln m+\frac12\ln d$ of the one-copy estimate.

The ordinary maximally entangled state, $V=\mb I$ in \eqref{eq:twisted}, gives a pure retained state for the six pairs of flags with $i+j=0$ modulo 6 and the maximally mixed state for the other thirty, hence the mean entropy $\frac53\ln5$~\cite{Supplement}. Can a single $V$ give rank five for \emph{every} pair?

Let $p$ be a prime, and consider a pure state of a retained and a discarded system with the amplitudes
\begin{equation}
 p^{-(r+s)/2}\exp\Bigl[\frac{2\pi\mathrm i}{p}\bigl(\phi(z)+\psi(w)+z^{\T}Dw\bigr)\Bigr],
 \label{eq:bilinear}
\end{equation}
where $z\in\mb F_p^r$ labels the retained and $w\in\mb F_p^s$ the discarded system. Without the phases $\phi$ and $\psi$, each row $z$ is a character of $w$. Rows with equal $D^{\T}z$ coincide, distinct characters are orthogonal, and each of them occurs equally often. Hence the retained state is flat of rank $p^t$, where $t$ is the rank of $D$, and its entropy is $t\ln p$. Our goal is $t=1$ for every pair of flags.

Consider the maximally entangled states
\begin{equation}
 \ket{\Omega_c}=\frac1{25}\sum_{r,h,t,k\in\F}\omega^{rk+cht}\,\ket{r,h}\otimes\ket{t,k}
 \label{eq:seed}
\end{equation}
with a free multiplier $c\ne0$. This is \eqref{eq:twisted} for the unitary $V_c$ with $\bra{t,k}V_c\ket{r,h}=\omega^{rk+cht}/5$, which pairs the first system of each copy with the second system of the other copy by a Fourier transform. The sum over the input of each gate $J^i$ is then a Gauss sum,
\begin{equation}
 \sum_{h\in\F}\bra yJ^i\ket h\,\omega^{cht}=\pm\,\omega^{\alpha_i(y^2-c^2t^2/2)+c\beta_iyt},
 \label{eq:gauss}
\end{equation}
with a sign which depends only on $i$ and with the coefficients
\begin{equation}
 \begin{array}{c|rrrrrr}
 i&0&1&2&3&4&5\\ \hline
 \alpha_i &0&-1&1&0&-1&1\\
 \beta_i &1&2&-2&-1&-2&2
 \end{array}
 \label{eq:gates}
\end{equation}
which satisfy $\alpha_i^2-2\beta_i^2=-2$. Let $z=(b,b')^{\T}$ label the retained and $w=(u,u')^{\T}$ the discarded systems of the two copies. Undoing the subtractions, which sends $(b,u)$ to $(r,y)=(b+u,b+2u)$, we find that the amplitude of $(U_i\otimes U_j)\ket{\Omega_c}$ is $1/25$ times the product of \eqref{eq:gauss} at $(y,t)=(b+2u,b'+u')$ and of the same sum for $J^j$ with $c=1$ at $(y,t)=(b'+2u',b+u)$. This has the form \eqref{eq:bilinear}, and the terms which mix $z$ and $w$ give
\begin{equation}
 D_{ij}(c)=
 \begin{pmatrix}-\alpha_i-\alpha_j&c\beta_i+2\beta_j\\
       2c\beta_i+\beta_j&-c^2\alpha_i-\alpha_j\end{pmatrix}.
 \label{eq:mixed}
\end{equation}
By the quadratic identity,
\begin{equation}
 \det D_{ij}(c)=(1+c^2)(\alpha_i\alpha_j-2).
 \label{eq:det}
\end{equation}
The second factor never vanishes, since $\alpha_i\alpha_j\in\{0,\pm1\}$, and $D_{ij}(c)\ne0$, since its off-diagonal entries cannot both vanish for $\beta_i,\beta_j\ne0$. Thus $D_{ij}(c)$ has rank one for all 36 pairs of flags if and only if $c^2=-1$, that is, $c=\pm2$, whereas for $c=\pm1$ all retained states are maximally mixed. For $c=2$ each retained state is flat of rank five. The flags are orthogonal, hence $R(V_2)=36\cdot5=180$ and $s_2\le\ln5$.

The same input carries a message. For $(m,n)\in\F^2$ let
\begin{equation}
 \ket{\Psi_{mn}}=\frac1{25}\sum_{r,h,t,k\in\F}\omega^{rk+2ht+nr-mk}\,\ket{r,h}\otimes\ket{t,k},
 \label{eq:psi}
\end{equation}
which is prepared from two Bell pairs connecting the two copies by local gates~\cite{Supplement}. At the flags $i,j$ the message adds the phase $\omega^{\lambda_{mn}^{\T}z}$ to the retained labels, where
\begin{equation}
 \lambda_{mn}=(n+\alpha_jm,\,-\beta_jm)^{\T}.
 \label{eq:message}
\end{equation}
Choose $\delta\ne0$ in the kernel of $D_{ij}(2)^{\T}$. Shifting $z$ by $\delta$ leaves the mixed term unchanged and changes the remaining quadratic phase by a phase $\omega^{\eta^{\T}z}$, up to a constant. Hence the retained state commutes with the product $A=W(\delta_1,\eta_1)\otimes W(\delta_2,\eta_2)$ of two Weyl operators, and~\cite{Supplement}
\begin{equation}
 \rho_{ij}^{mn}=\tfrac15\,\Pi_s(A),\qquad s=-\lambda_{mn}^{\T}\delta ,
 \label{eq:decoder}
\end{equation}
where $\Pi_s(A)$ is the projection onto the eigenspace of $A$ with the eigenvalue $\omega^s$, of dimension five. The receiver measures the two Weyl operators separately on $B$ and $B'$ and adds the exponents of the two outcomes, which gives the symbol $s$ with certainty. For $m=n=0$ these are the two observables in \eqref{eq:survival}. For instance, $\delta=(0,1)^{\T}$ for $i=j=0$, and the receiver reads $s=m$.

In general $s=pm-vn$, where $(v,p)\ne(0,0)$ depends only on $j-i$ modulo 6~\cite{Supplement}. Hence each pair of flags gives a uniform symbol for a uniform message, and a random coding argument over words in $\F^2$ achieves rates arbitrarily close to $\frac12\log_25$ bits per channel use~\cite{Supplement}, with entanglement only within each pair of copies.

\emph{Proof of Theorem~\ref{thm:main}.---}
Apply Proposition~\ref{prop:criterion} to $\mc N$ with $\ell=\ln6+0.805289$ and $R=180$. The two gaps of $\Phi$ are equal to $2s_1-s_2$, and
\begin{equation}
 2s_1-s_2\ge2\ell-\ln R=1.610578-\ln5>0.001140 .
\end{equation}
Since $\chi_{\max}(\Phi)=\ln5-s_1$ and $\mc C(\Phi)\ge\frac12\chi_{\max}(\Phi\otimes\Phi)\ge\frac12\ln5$, \eqref{eq:rate} follows~\cite{Supplement}.

\emph{Discussion.---}
The six splittings have two complementary properties. Their quadratic identity $\alpha_i^2-2\beta_i^2=-2$ pairs the retained observables across two copies. For one copy, the SDP bounds the average entanglement across the six splittings from below. Can one explain this second property analytically? We expect that the true gap is much larger than the one which we prove: the smallest average entropy which we found numerically is $0.8334$, which would correspond to a gain of about $0.04$ bits per channel use~\cite{Supplement}.

Compared with the 50-qubit example of~\cite{Wu2026code}, the proved gain increases from the order $10^{-8}$ to the order $10^{-3}$, and each of the six circuits consists of three Clifford gates. Our code lies far beyond the quantum Hamming bound~\cite{Gottesman1996} and has a large defect, which Propositions~\ref{prop:criterion} and~\ref{prop:sdp} replace by higher moments of the error overlaps. Finally, additivity holds for all qubit-to-qubit channels~\cite{Kitamura2026,Wu2026}. A natural question is realize the properties of the six splittings on fewer input qubits, say 2, 3 or 4 qubits?

% Authors: please adapt this statement to the final division of work.
\emph{Acknowledgments.---}
ChatGPT Astra 6.2 and 6.3 assisted with the code interpretation, the reconstruction of the dual solution, verification programs and an earlier draft. Claude Fable 5.2 assisted with the revisions of the manuscript and with independent checks of the code, entangled outputs, entropy bound and relaxation.

\emph{Data availability.---}
The Lean formalization, the programs that construct and verify a solution of the dual SDP proving Lemma~\ref{lem:sdpbound}, and independent numerical checks are available online~\cite{Repository}.
% Authors: the repository does not contain the arrays of the dual solution (cycles.npz). If they are added, write
% "The Lean formalization, the solution of the dual SDP that proves Lemma~\ref{lem:sdpbound}, the programs that verify it,
% and independent numerical checks are available online~\cite{Repository}.", and replace the commit hash in the bib entry Repository.

\IfFileExists{marcotomPB-appearance.bst}{\bibliographystyle{marcotomPB-appearance}}{\bibliographystyle{apsrev4-2}}
% Suppress only the bibliography's contents entry.
\let\OriginalAddContentsLine\addcontentsline
\renewcommand{\addcontentsline}[3]{}
\bibliography{five_qubit_letter}
\let\addcontentsline\OriginalAddContentsLine

\clearpage

\onecolumngrid
\renewcommand{\appendixname}{Section}
\appendix
% The prl style of REVTeX prints no section numbers: it sets the counter secnumdepth to -\maxdimen.
% The next lines number the four sections of the Supplemental Material 1 to 4, in the headings and in the
% table of contents, so that \ref to their labels prints the number. Run LaTeX twice after this change.
\makeatletter
\setcounter{secnumdepth}{2}
\renewcommand{\p@subsection}{}
\makeatother

\vspace*{1cm}
\begin{center}
    {\Large\bfseries Supplemental Material: Low dimensional constructions to superadditivity of classical communication over quantum channels}
\end{center}
\vspace{1cm}
\setcounter{page}{1}

This supplement provides the proofs of the results in the Letter. Throughout, $\|X\|$ is the operator norm, $\|X\|_2=(\Tr X^\dagger X)^{1/2}$ is the Hilbert--Schmidt (Frobenius) norm, all logarithms are natural, and $S(\sigma)=-\Tr(\sigma\ln\sigma)$ is the von Neumann entropy. As in the Letter, the labels of five-level systems and the exponents of $\omega=e^{2\pi\mathrm i/5}$ are elements of the field $\F$, and fractions denote division in $\F$; for instance, $1/2=3$, $1/3=2$ and $1/4=-1$. Moreover, $J$ is the matrix \eqref{eq:J}, which we also call the gate $J$, $K_{i,u}$ are the operators \eqref{eq:kraus}, and $\Phi$ is the channel \eqref{eq:Phi} on five qubits. The span of the 25 labeled basis states $\ket{r,h}$ of the five qubits is identified with $\C^5\otimes\C^5$, $\mc N$ is the restriction of $\Phi$ to it, $L$ is the encoder \eqref{eq:code}, $\Cd$ is the code space, and $U_i$ are the six unitaries \eqref{eq:Ut}.

The supplement follows the sections of the Letter. Section~\ref{subsec:supp-structure} proves the statements on the structure of the channel: the properties of the gate $J$, the code, the Kraus operators, the unitary errors, and the identities which reduce Theorem~\ref{thm:main} to the two estimates \eqref{eq:two-bounds}. Section~\ref{subsec:supp-one} proves the one-copy estimate $s_1>\frac12\ln5$. Section~\ref{subsec:supp-two} proves the two-copy estimate $s_2\le\ln5$ and the statements on the message and its decoding. Section~\ref{subsec:supp-numerics} contains the numerical verification: the constants in Theorem~\ref{thm:main} and the verification of the dual solution that proves Lemma~\ref{lem:sdpbound}.

All statements of Sections~\ref{subsec:supp-structure} and~\ref{subsec:supp-two} are proved analytically. In Section~\ref{subsec:supp-one}, the proof of the scalar inequality \eqref{eq:scalar} ends with a finite computation with rational numbers, and Lemma~\ref{lem:sdpbound} is an upper bound on the value of a semidefinite program (SDP). Its proof consists of a symmetry reduction, which is analytic, and of an explicit feasible point of the dual SDP, which we call the dual solution. All the analytic results, and numerical Python codes can be found in \cite{Repository}.

\tableofcontents

\subsection{Structure of the channel}
\label{subsec:supp-structure}

This section proves the statements of the section ``Structure of the channel'' of the Letter: the properties of the gate $J$, the description of $\Phi$ by a code with unitary errors, and the identities $\Smin(\Phi^{\otimes N})=N\ln6+s_N$ and $\chi_{\max}(\Phi^{\otimes N})=N\ln5-s_N$, which reduce Theorem~\ref{thm:main} to the two estimates \eqref{eq:two-bounds}.

\subsubsection*{The gate $J$ and the Weyl operators}

\emph{Gauss sums.} For $a\ne0$ and $b$ in $\F$,
\begin{equation}\label{eq:supp-gauss}
 \sum_{h\in\F}\omega^{ah^2+bh}=\epsilon(a)\,\sqrt5\;\omega^{-b^2/(4a)},\qquad\epsilon(\pm1)=1,\quad\epsilon(\pm2)=-1 .
\end{equation}
Indeed, completing the square reduces the sum to the case $b=0$, and $\sum_h\omega^{ah^2}=1+2(\omega^a+\omega^{-a})$ is equal to $\sqrt5$ for $a=\pm1$ and to $-\sqrt5$ for $a=\pm2$.

\emph{The powers of $J$.} By \eqref{eq:J}, the matrix $J$ is the product of the discrete Fourier transform with the entries $5^{-1/2}\omega^{2yh}$ and of the diagonal matrix with the entries $\omega^{2y^2}$ from both sides. Hence $J$ is unitary and symmetric.

\begin{table}[htbp]
\caption{The six powers of the gate $J$ in \eqref{eq:J}, the coefficients $\alpha_i,\beta_i$ in \eqref{eq:gates}, and the signs $\epsilon_i$ in \eqref{eq:supp-kernel}.}
\label{tab:gates}
\begin{ruledtabular}
\begin{tabular}{clrrr}
$i$ & $\bra yJ^i\ket h$ & $\alpha_i$ & $\beta_i$ & $\epsilon_i$\\ \hline
$0$ & $\delta_{y,h}$ & $0$ & $1$ & $1$\\
$1$ & $5^{-1/2}\,\omega^{2(y^2+yh+h^2)}$ & $-1$ & $2$ & $-1$\\
$2$ & $5^{-1/2}\,\omega^{-2(y^2-yh+h^2)}$ & $1$ & $-2$ & $-1$\\
$3$ & $\delta_{y,-h}$ & $0$ & $-1$ & $1$\\
$4$ & $5^{-1/2}\,\omega^{2(y^2-yh+h^2)}$ & $-1$ & $-2$ & $-1$\\
$5$ & $5^{-1/2}\,\omega^{-2(y^2+yh+h^2)}$ & $1$ & $2$ & $-1$
\end{tabular}
\end{ruledtabular}
\end{table}

\begin{lemma}[Powers of $J$]\label{lem:gates}
The gate $J^3$ is the reflection $\ket h\mapsto\ket{-h}$, hence $J^6=\mb I$, and the six powers of $J$ have the matrix elements in Table~\ref{tab:gates}. Moreover, for $c\ne0$ and $y,t$ in $\F$,
\begin{equation}\label{eq:supp-kernel}
 \sum_{h\in\F}\bra yJ^i\ket h\,\omega^{cht}=\epsilon_i\,\omega^{\alpha_i(y^2-c^2t^2/2)+c\beta_iyt}
\end{equation}
with the coefficients and signs in Table~\ref{tab:gates}, and $\alpha_i^2-2\beta_i^2=-2$ for every $i$.
\end{lemma}

\begin{proof}
By \eqref{eq:supp-gauss} with $a=4=-1$, and since $1/4=-1$,
\begin{align*}
 \bra yJ^2\ket t&=\frac15\,\omega^{2y^2+2t^2}\sum_{h\in\F}\omega^{4h^2+2(y+t)h}=5^{-1/2}\,\omega^{2y^2+2t^2+(y+t)^2}=5^{-1/2}\,\omega^{-2(y^2-yt+t^2)},\\
 \bra yJ^3\ket t&=\sum_{h\in\F}\bra yJ^2\ket h\bra hJ\ket t=\frac15\,\omega^{2t^2-2y^2}\sum_{h\in\F}\omega^{2h(y+t)}=\delta_{y,-t}.
\end{align*}
Thus $J^3$ is the reflection, and $J^4=J^3J$ and $J^5=J^3J^2$ are obtained from $J$ and $J^2$ by replacing $y$ with $-y$. This gives the second column of the table.

For $i=0$ and $i=3$ the sum in \eqref{eq:supp-kernel} has a single term, which is $\omega^{cyt}$ and $\omega^{-cyt}$, respectively. For the other four gates the table reads $\bra yJ^i\ket h=5^{-1/2}\omega^{\alpha_i(y^2+h^2)/2+2\tau_iyh}$ with $\tau_i=1$ for $i=1,2$ and $\tau_i=-1$ for $i=4,5$. By \eqref{eq:supp-gauss} with $a=\alpha_i/2=\mp2$ and $b=2\tau_iy+ct$, the sum is $-\omega^{e}$ with
\[
 e=\frac{\alpha_iy^2}2-\frac{(2\tau_iy+ct)^2}{2\alpha_i}=\alpha_i\Bigl(y^2-\frac{c^2t^2}2\Bigr)-2\tau_i\alpha_i\,cyt ,
\]
where we used $1/\alpha_i=\alpha_i$ and $1/2-2=1$. Hence $\beta_i=-2\tau_i\alpha_i$ and $\epsilon_i=-1$. Finally $\alpha_i^2-2\beta_i^2$ is $-2$ for $(\alpha_i,\beta_i)=(0,\pm1)$ and $1-8=-2$ for $\alpha_i=\pm1$, $\beta_i=\pm2$.
\end{proof}

\emph{Weyl operators.} The Weyl operators $W(q,p)$, $q,p\in\F$, in \eqref{eq:weyl} are unitary and satisfy
\begin{equation}\label{eq:supp-product}
 W(q,p)\,W(q',p')=\omega^{(pq'-qp')/2}\,W(q+q',p+p').
\end{equation}
Hence $W(q,p)^\dagger=W(-q,-p)$ and $W(q,p)^a=W(aq,ap)$ for $a\in\F$, and two Weyl operators commute up to a power of $\omega$. Moreover, $\Tr W(q,p)=0$ unless $q=p=0$. Therefore a Weyl operator other than the identity has the five fifth roots of unity as simple eigenvalues, and
\begin{equation}\label{eq:supp-twirl}
 \frac1{25}\sum_{q,p\in\F}W(q,p)\,Y\,W(q,p)^\dagger=\Tr(Y)\,\frac{\mb I}{5}
\end{equation}
for every $5\times5$ matrix $Y$; see, e.g.,~\cite{Gross2006}. The gate $J$ is a Clifford gate: with the phase gate $\ket h\mapsto\omega^{h^2/2}\ket h$, whose inverse maps $W(q,p)$ to $W(q,p-q)$, and the Fourier transform with the entries $5^{-1/2}\omega^{2yh}$, which maps $W(q,p)$ to $W(-p/2,2q)$, we obtain
\begin{equation}\label{eq:supp-JW}
 J\,W(q,p)\,J^\dagger=W(3q+2p,\,4q+3p).
\end{equation}

\subsubsection*{The code and the channel}

\emph{The encoder and the Kraus operators.} For $i=0$ the unitary \eqref{eq:Ut} is the permutation $U_0\ket{r,y}=\ket{2r-y}\otimes\ket{y-r}$ of the basis, which is the product of the two controlled subtractions $\ket{r,y}\mapsto\ket{r,y-r}$ and $\ket{r,u}\mapsto\ket{r-u,u}$ and has the inverse $\ket{b,u}\mapsto\ket{b+u,b+2u}$. In general $U_i=U_0(\mb I\otimes J^i)$, so all $U_i$ are unitary. Since $L=6^{-1/2}\sum_i\ket i\otimes U_i$,
\begin{equation}\label{eq:supp-balance}
 L^\dagger L=\frac16\sum_{i=0}^5U_i^\dagger U_i=\mb I,\qquad
 L^\dagger\bigl(\ket i\bra i\otimes\mb I_{BE}\bigr)L=\frac16\,U_i^\dagger U_i=\frac{\mb I}6 .
\end{equation}
Thus $L$ is an isometry, the 25 vectors $L\ket{r,h}$ are an orthonormal basis of the code space $\Cd$, $P=LL^\dagger$ is the projection onto $\Cd$, and every codeword gives the same probability $1/6$ to each flag. Let $E_{i,u}=\ket i\bra i\otimes\mb I_B\otimes\bra u_E$ be the 30 Kraus operators in \eqref{eq:errors}. Then $E_{i,u}L=6^{-1/2}\ket i\otimes(\mb I_B\otimes\bra u)U_i$. The coefficient of $\ket b\otimes\ket u$ in $U_i\ket{r,h}$ vanishes unless $b=r-u$, and then it is $\bra{r+u}J^i\ket h$. Hence $E_{i,u}L$ is the operator $K_{i,u}$ in \eqref{eq:kraus} on the labeled levels. Summing $K_{i,u}\rho K_{i,u}^\dagger$ over $u$ is the partial trace over $E$, which gives \eqref{eq:channel}. The identity \eqref{eq:errors} is proved in Lemma~\ref{lem:codetest}.

\emph{The seven levels without a label.} Let $Q$ be the projection onto the span of the 25 labeled basis states of the five qubits. The operator $R=\sum_{s=25}^{31}\ket{s-25}\bra s$ maps the seven other basis states isometrically to the labeled basis states with the numbers $0,\ldots,6$, which are $\ket{0,0},\ldots,\ket{0,4},\ket{1,0},\ket{1,1}$, and it vanishes on the labeled levels. Hence $R=QR$ and $R^\dagger R=\mb I-Q$. The operators \eqref{eq:kraus} satisfy $K_{i,u}=K_{i,u}Q$ and $\sum_{i,u}K_{i,u}^\dagger K_{i,u}=Q$, hence $\sum_{i,u}(K_{i,u}R)^\dagger K_{i,u}R=R^\dagger QR=\mb I-Q$. Therefore the 60 operators $K_{i,u}$ and
\[
 K_{i,u}R=\frac1{\sqrt6}\sum_{5r+h\le6}\bra{r+u}J^i\ket h\;\ket{i,r-u}\bra{25+5r+h}
\]
are the Kraus operators of a channel on five qubits. It is the channel \eqref{eq:Phi}, because $K_{i,u}\rho K_{i,u}^\dagger=K_{i,u}Q\rho\,QK_{i,u}^\dagger$, and
\begin{equation}\label{eq:supp-fold}
 \Phi=\mc N\circ\mc E,\qquad\mc E(\rho)=Q\rho\,Q+R\rho R^\dagger .
\end{equation}
The channel $\mc E$ consists of the binary measurement $\{Q,\mb I-Q\}$ and of the relabeling $R$ if the outcome is $\mb I-Q$, as in Fig.~\ref{fig:channel}. It maps the states of five qubits onto the states on the labeled levels, and it fixes the latter. Hence $\mc E^{\otimes N}$ maps the states of $5N$ qubits onto the states on $(\C^5\otimes\C^5)^{\otimes N}$. Therefore $\Phi^{\otimes N}$ and $\mc N^{\otimes N}$ have the same sets of output states and the same sets of output ensembles, and
\begin{equation}\label{eq:supp-same}
 \Smin(\Phi^{\otimes N})=\Smin(\mc N^{\otimes N}),\qquad\chi_{\max}(\Phi^{\otimes N})=\chi_{\max}(\mc N^{\otimes N})\qquad\text{for every }N .
\end{equation}

\begin{lemma}[Covariance]\label{lem:covariance}
For every $i$ and all $q,p,q',p'\in\F$, the operator $U_i\bigl(W(q,p)\otimes W(q',p')\bigr)U_i^\dagger$ is a product of a Weyl operator on $B$ and a Weyl operator on $E$. In particular, \eqref{eq:covariance} holds.
\end{lemma}

\begin{proof}
By \eqref{eq:supp-JW}, conjugation with $\mb I\otimes J^i$ maps $W(q,p)\otimes W(q',p')$ to a product of the same form. For $U_0$ we compute, with $(b,u)=(2r-y,y-r)$,
\[
 U_0\bigl(W(q,p)\otimes W(q',p')\bigr)\ket{r,y}=\omega^{p(b+u+q/2)+p'(b+2u+q'/2)}\,\ket{b+2q-q'}\otimes\ket{u+q'-q},
\]
and the exponent is equal to $(p+p')\bigl(b+\frac{2q-q'}2\bigr)+(p+2p')\bigl(u+\frac{q'-q}2\bigr)$. Hence
\begin{equation}\label{eq:supp-U0W}
 U_0\bigl(W(q,p)\otimes W(q',p')\bigr)U_0^\dagger=W(2q-q',\,p+p')\otimes W(q'-q,\,p+2p').
\end{equation}
For $q'=p'=0$ the gate $J^i$ does not act, and \eqref{eq:supp-U0W} is \eqref{eq:covariance}.
\end{proof}

\emph{Minimum output entropy and Holevo information.} We verify the assumptions \eqref{eq:twirl} of Proposition~\ref{prop:criterion} for $\mc N$, with $D_g=W(q,p)\otimes\mb I$ and $Y_g=\mb I_6\otimes W(2q,p)$, where $g=(q,p)$ runs through $\F^2$. By \eqref{eq:covariance}, $\Tr_E(U_iD_g\rho D_g^\dagger U_i^\dagger)=W(2q,p)\Tr_E(U_i\rho U_i^\dagger)W(2q,p)^\dagger$ for every $i$, which is the first identity. As $(q,p)$ runs through $\F^2$, so does $(2q,p)$, and \eqref{eq:supp-twirl} gives the second identity, because the average is $\frac16\sum_i\ket i\bra i\otimes\mb I_B/5=\mb I_{30}/30$. With \eqref{eq:reduction}, \eqref{eq:supp-same} and $\Smin(\mc N^{\otimes N})=N\ln6+s_N$ we obtain $\chi_{\max}(\Phi^{\otimes N})=N\ln30-N\ln6-s_N=N\ln5-s_N$. The identity for the minimum output entropy holds because
\[
 \mc N^{\otimes N}(\rho)=\frac1{6^N}\sum_{i_1,\ldots,i_N}\ket{i_1\cdots i_N}\bra{i_1\cdots i_N}\otimes\sigma_{i_1\cdots i_N}(\rho)
\]
has the entropy $N\ln6$ plus the average of the entropies $S(\sigma_{i_1\cdots i_N}(\rho))$, which is a concave function of $\rho$ and attains its minimum at a pure state. Finally, the Gram matrix $G_x$ of the 30 vectors $K_{i,u}x$ is block diagonal in $i$, and its block with the flag $i$ has the entries $\frac16\bra x U_i^\dagger(\mb I_B\otimes\ket u\bra v)U_i\ket x$. This is $1/6$ times the transpose of the state of $E$ after $U_i$, which has the same positive eigenvalues as $\sigma_i(x)$.

\subsubsection*{Unitary errors and the code test}

In~\cite{Wu2026code}, a code $P$ on $\C^n$ and unitary errors $T_1,\ldots,T_k$ define the channel
\begin{equation}\label{eq:codetest}
 \mc D_P(X)=\mc D(PXP)+\Tr[(\mb I-P)X]\,\frac{\mb I_n}{n},\qquad\mc D(X)=\frac1k\sum_{\alpha=1}^kT_\alpha XT_\alpha^\dagger .
\end{equation}
For our code, $n=k=150$, $P=LL^\dagger$ is the projection onto the code space $\Cd$, and $T_\alpha$ are the errors \eqref{eq:unitary-errors}.

\begin{lemma}[Code test]\label{lem:codetest}
The identity \eqref{eq:errors} holds for every operator $X$ on $\mc H$. Moreover, for every operator $\rho$ on $\C^5\otimes\C^5$ and every operator $X$ on $\mc H$,
\begin{equation}\label{eq:supp-mixture}
 \mc D(L\rho L^\dagger)=\mc N(\rho)\otimes\frac{\mb I_E}5,\qquad
 \mc D_P(X)=\mc N\Bigl(L^\dagger XL+\Tr[(\mb I-P)X]\,\frac{\mb I_{25}}{25}\Bigr)\otimes\frac{\mb I_E}5 .
\end{equation}
Consequently, $\Smin(\mc D_P^{\otimes N})=\Smin(\mc N^{\otimes N})+N\ln5$ and $\chi_{\max}(\mc D_P^{\otimes N})=\chi_{\max}(\mc N^{\otimes N})$ for every $N$.
\end{lemma}

\begin{proof}
Write $X=\sum_{i,i'}\ket i\bra{i'}\otimes X_{ii'}$ with operators $X_{ii'}$ on $B\otimes E$. The average of $Z_6^l(\,\cdot\,)Z_6^{-l}$ over $l$ removes the terms with $i\ne i'$, because the six diagonal entries of $Z_6$ are different. The average over the Weyl operators on $E$ replaces $X_{ii}$ by $\Tr_E(X_{ii})\otimes\mb I_E/5$, by \eqref{eq:supp-twirl}. Since $\sum_uE_{i,u}XE_{i,u}^\dagger=\ket i\bra i\otimes\Tr_E(X_{ii})$, this is \eqref{eq:errors}. For $X=L\rho L^\dagger$ we have $E_{i,u}L=K_{i,u}$, which gives the first identity in \eqref{eq:supp-mixture}. For the second one, $PXP=L(L^\dagger XL)L^\dagger$ gives $\mc D(PXP)=\mc N(L^\dagger XL)\otimes\mb I_E/5$, and $\mc N(\mb I_{25}/25)=\mb I_{30}/30$ gives $\mb I_{150}/150=\mc N(\mb I_{25}/25)\otimes\mb I_E/5$. The map $X\mapsto L^\dagger XL+\Tr[(\mb I-P)X]\,\mb I_{25}/25$ is a channel with the right inverse $\rho\mapsto L\rho L^\dagger$. Hence the output states of $\mc D_P^{\otimes N}$ are those of $\mc N^{\otimes N}$ with the additional factor $(\mb I_E/5)^{\otimes N}$.
\end{proof}

\emph{The criterion in two normalizations.} The criterion of Proposition~\ref{prop:criterion} applies to the noise $\mc D$ on the code as well, with the Kraus operators $T_\alpha L/\sqrt{150}$. With $h$ from \eqref{eq:scalar}, the maximally mixed factor adds $\ln5$ to the one-copy bound and multiplies the two-copy rank by 25, so that the gap $2\ell-\ln R$ is the same:
\begin{center}
\begin{tabular}{lcccc}
\hline\hline
Channel on the logical input & $D$ & $f(t)$ & $\ell$ in \eqref{eq:one-test} & $R(V_2)$\\ \hline
$\mc N$ & $30$ & $t\,[\ln 6+h(6t)]$ & $\ln 6+0.805289$ & $180$\\
$\mc D(L\,\cdot\,L^\dagger)$ & $150$ & $t\,[\ln30+h(30t)]$ & $\ln30+0.805289$ & $4500$\\
\hline\hline
\end{tabular}
\end{center}
The values of $\ell$ and of $R(V_2)$ are proved in Sections~\ref{subsec:supp-one} and~\ref{subsec:supp-two}.

\emph{Codes with a uniform flag.} Our code is an instance of the following structure. Let $L$ be an isometric encoder with the code projection $P=LL^\dagger$, let the physical space be $\C^m\otimes B\otimes E$ with $\dim B=d$ and $\dim E=e$, and let the code have dimension $de$. Write $\Pi_i=\ket i\bra i\otimes\mb I_{BE}$. Then
\begin{equation}\label{eq:balance}
 P\,\Pi_iP=P/m\quad\text{for all }i\qquad\Longleftrightarrow\qquad
 U_i=\sqrt m\,(\bra i\otimes\mb I_{BE})L\ \text{ is unitary for all }i ,
\end{equation}
which follows from $L^\dagger\Pi_iL=U_i^\dagger U_i/m$ and the equality of the dimensions. The condition says that the flag reveals no information about the logical input. In this case the noise which reads the flag and discards $E$ gives the channel $\mc N(\rho)=\frac1m\sum_i\ket i\bra i\otimes\Tr_E(U_i\rho U_i^\dagger)$, as in \eqref{eq:channel}. The condition \eqref{eq:balance} alone supplies neither of the two entropy estimates.

\subsection{One-copy estimate}
\label{subsec:supp-one}

This section proves the one-copy estimate $s_1\ge0.805289>\frac12\ln5$ in \eqref{eq:two-bounds}. We first show that the criterion of~\cite{Wu2026code} and, more generally, a bound on the purity of the outputs cannot give this estimate. We then prove the scalar inequality \eqref{eq:scalar} and Proposition~\ref{prop:sdp}, show that the SDP \eqref{eq:sdp} of Lemma~\ref{lem:sdpbound} is the lowest level of the relaxation for our code, and reduce its dual by symmetry to 625 matrix inequalities of the orders 195 and 190. Section~\ref{subsec:supp-numerics} describes the verification of these inequalities for an explicit dual solution.

\subsubsection*{The defect criterion and the purity bound}

\emph{Error overlaps.} For a unit vector $x\in\C^5\otimes\C^5$, the Gram matrix $G_x^{\rm err}$ of the 150 vectors $T_\alpha Lx/\sqrt{150}$ has the positive eigenvalues of $\mc D(Lxx^\dagger L^\dagger)=\mc N(xx^\dagger)\otimes\mb I_E/5$, where $\mc D$ is the mixture of the errors in \eqref{eq:codetest}. These are the positive eigenvalues of the matrices $\sigma_i(x)/30$, each of them repeated five times for each $i$. Hence
\begin{equation}\label{eq:gram-moments}
 30^{\,j-1}\,\Tr\bigl[(G_x^{\rm err})^j\bigr]=\frac16\sum_{i=0}^5\Tr\bigl[\sigma_i(x)^j\bigr]\qquad(j\ge1).
\end{equation}

\emph{The defect.} Following~\cite{Wu2026code}, the Knill--Laflamme defect~\cite{KnillLaflamme1997} of the code is given by the sum of the squared off-diagonal overlaps of the error images,
\begin{equation}\label{eq:defect}
 C(P)^2=\sup_{\|x\|=1}\sum_{\alpha\ne\beta}\bigl|\langle T_\alpha Lx,T_\beta Lx\rangle\bigr|^2
 =750\,\sup_{\|x\|=1}\frac16\sum_{i=0}^5\Tr\sigma_i(x)^2-150\ \ge\ 200 .
\end{equation}
The equality follows from \eqref{eq:gram-moments} with $j=2$ after multiplication by $150^2$, since the 150 diagonal terms are equal to one. For the lower bound take $x=\ket{0,0}$. For $i=0,3$ the vector $U_i\ket{0,0}=\ket0\otimes\ket0$ is a product vector. For the other four flags $J^i\ket0$ is a superposition of all five basis vectors with coefficients of modulus $5^{-1/2}$, so that $U_i\ket{0,0}=\sum_y\bra yJ^i\ket0\,\ket{-y}\otimes\ket y$ is maximally entangled. Hence the mean purity is $\frac16(2+\frac45)=\frac7{15}$, and $C(P)^2\ge750\cdot\frac7{15}-150=200$.

\emph{Comparison with the bounds of~\cite{Wu2026code}.} Theorem~1 of~\cite{Wu2026code} states for the rate $r=\Tr P/n\ge1/k$ and $C=C(P)$ that
\[
 \Smin(\mc D_P)\ge\ln k-\ln\Bigl(1+\frac{C^2}{k}\Bigr),\qquad
 \Smin(\mc D_P\otimes\overline{\mc D_P})\le2\ln k-\frac1k\,D_{\rm b}\bigl(r\,\big\|\,1/k\bigr),
\]
where $D_{\rm b}$ is the binary relative entropy, and that the first bound can be improved to $\ln k-L(c)/k$ with $L(c)=c+(1-c)\ln(1-c)$ if $C\le c\le1$. This leads to the criterion $D_{\rm b}(r\|1/k)>2L(c)$ for nonadditivity. In our example $k=150$, $r=1/6$, $\Smin(\mc D_P)=\ln150-\ln5+s_1$, and $1+C^2/k$ is five times the supremum of the mean purity. Thus the first bound is the purity bound
\[
 s_1\ \ge\ -\ln\,\sup_{\|x\|=1}\frac16\sum_{i=0}^5\Tr\sigma_i(x)^2 ,
\]
whose right-hand side is at most $\ln(15/7)=0.7621\ldots$, whereas \eqref{eq:two-bounds} requires more than $\frac12\ln5=0.8047\ldots$. The improved bound and the criterion are not available because $C(P)>14$. The two-copy bound of~\cite{Wu2026code} improves on $2\ln k$ only by $D_{\rm b}(\frac16\|\frac1{150})/150<0.0027$, whereas the input $\Omega_2$ of the Letter improves on it by $\ln5$.

\subsubsection*{The scalar inequality}

\begin{proposition}[Entropy inequality]\label{prop:scalar}
The polynomial $h$ in \eqref{eq:scalar} satisfies $h(z)\le-\ln z$ for $0<z\le1$, with equality only at $z=1$. Consequently, $S(\sigma)\ge3.075-g(\sigma)$ for every state $\sigma$ in any dimension.
\end{proposition}

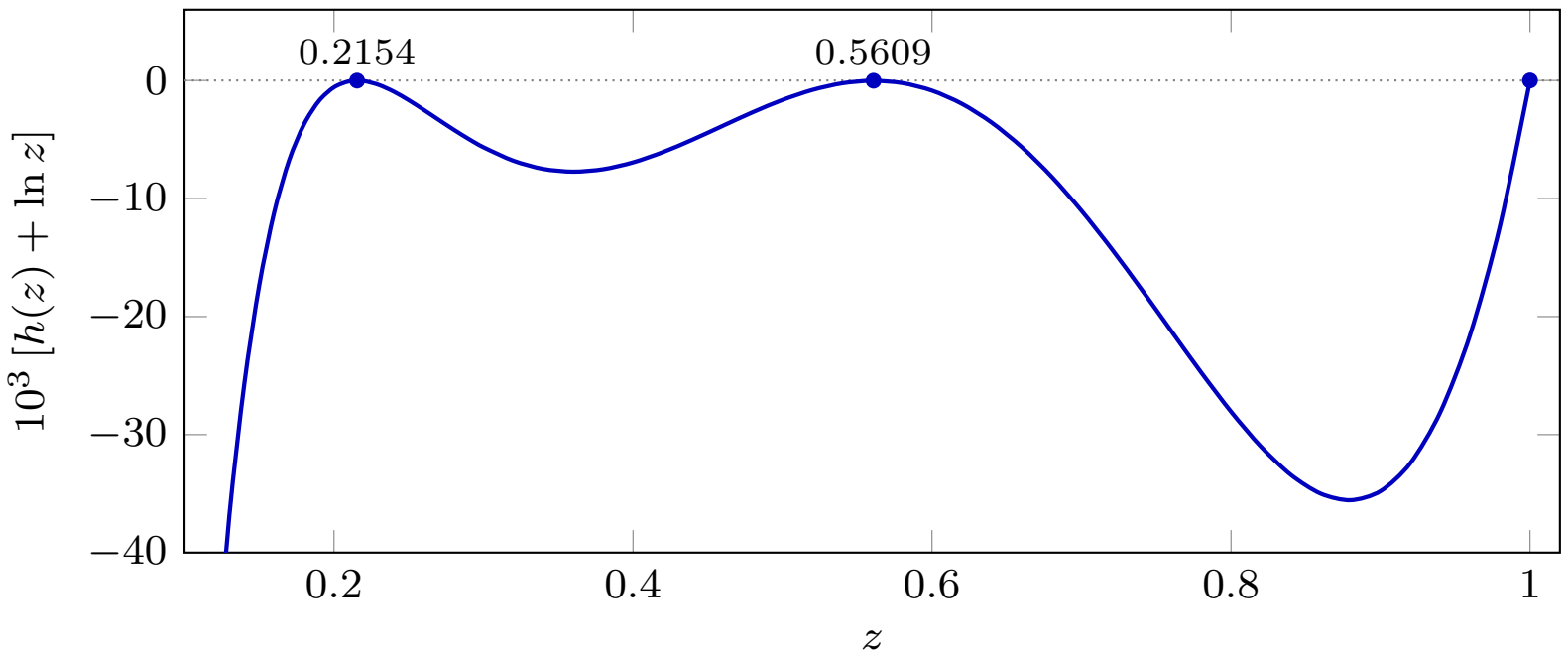
\begin{figure}[htbp]
\centering
\begin{tikzpicture}
\begin{axis}[
  width=0.6\textwidth, height=5.2cm, font=\footnotesize,
  xlabel={$z$}, ylabel={$10^3\,[h(z)+\ln z]$},
  xmin=0.1, xmax=1.02, ymin=-40, ymax=6,
  xtick={0.2,0.4,0.6,0.8,1.0}, ytick={-40,-30,-20,-10,0},
  tick label style={/pgf/number format/fixed},
]
\draw[gray,densely dotted] (axis cs:0.1,0)--(axis cs:1.02,0);
\addplot[blue!75!black,thick,smooth] coordinates {
(0.120,-51.49743) (0.130,-36.84023) (0.140,-25.69695) (0.150,-17.33215) (0.160,-11.16769) (0.170,-6.74416) (0.180,-3.69337) (0.190,-1.71821) (0.200,-0.57775) (0.210,-0.07599) (0.220,-0.05314) (0.230,-0.37896) (0.240,-0.94742) (0.250,-1.67249) (0.260,-2.48476) (0.270,-3.32872) (0.280,-4.16047) (0.290,-4.94587) (0.300,-5.65904) (0.320,-6.79879) (0.340,-7.49321) (0.360,-7.72349) (0.380,-7.51840) (0.400,-6.93937) (0.420,-6.06921) (0.440,-5.00344) (0.460,-3.84362) (0.480,-2.69195) (0.500,-1.64718) (0.520,-0.80112) (0.540,-0.23594) (0.560,-0.02193) (0.580,-0.21562) (0.600,-0.85826) (0.620,-1.97453) (0.640,-3.57144) (0.660,-5.63746) (0.680,-8.14167) (0.700,-11.03318) (0.720,-14.24049) (0.740,-17.67102) (0.760,-21.21069) (0.780,-24.72354) (0.800,-28.05139) (0.820,-31.01359) (0.840,-33.40675) (0.860,-35.00449) (0.880,-35.55731) (0.900,-34.79236) (0.920,-32.41330) (0.940,-28.10017) (0.960,-21.50928) (0.980,-12.27306) (1.000,0.00000)};
\fill[blue!75!black] (axis cs:0.21543,-0.0131) circle (1.5pt);
\fill[blue!75!black] (axis cs:0.56090,-0.0215) circle (1.5pt);
\fill[blue!75!black] (axis cs:1,0) circle (1.5pt);
\node[anchor=south,font=\scriptsize,inner sep=3pt] at (axis cs:0.21543,0) {$0.2154$};
\node[anchor=south,font=\scriptsize,inner sep=3pt] at (axis cs:0.56090,0) {$0.5609$};
\end{axis}
\end{tikzpicture}
\caption{The function $h(z)+\ln z$ of the scalar inequality \eqref{eq:scalar}, multiplied by $10^3$. It is negative on $(0,1)$ and vanishes at $z=1$. Its two interior maxima, near $z=0.2154$ and $z=0.5609$, are approximately $-1.3\times10^{-5}$ and $-2.2\times10^{-5}$.}
\label{fig:scalar}
\end{figure}

\emph{Choosing the polynomial.} For $0<a<b<1$, let $H$ be the polynomial of degree at most four which matches $-\ln z$ and its derivative at $a$ and at $b$, and $H(1)=0$. The error formula of Hermite interpolation gives
\[
 -\ln z-H(z)=-\frac{24}{5!\,\xi^5}\,(z-a)^2(z-b)^2(z-1)\ \ge\ 0\qquad(0<z\le1)
\]
with some $\xi>0$, because the fifth derivative of $-\ln z$ is $-24/z^5$. This motivates \eqref{eq:scalar}: the polynomial $h$ is close to such an interpolant with the nodes $a\approx0.2154$ and $b\approx0.5609$, see Fig.~\ref{fig:scalar}. Since its coefficients are rounded, we verify the inequality directly.

\begin{proof}[Proof of Proposition~\ref{prop:scalar}]
Let $F(z)=h(z)+\ln z$. The sign of $F'(z)=r(z)/z$ is the sign of
\begin{equation}\label{eq:quartic}
 r(z)=1+z\,h'(z)=1-10.3384\,z+36.578\,z^2-52.6776\,z^3+26.1344\,z^4 .
\end{equation}
We have $r(0)=1$ and $r(1)=0.6964$. The following table lists two intervals $[l,u]$ with rational enclosures of $r$ at their endpoints, an upper bound for $h'$ on the interval, and an upper bound for $h(l)-L_{20}(v)$, where
\[
 v=\frac{1-u}{1+u},\qquad L_{20}(v)=2\sum_{j=0}^{19}\frac{v^{2j+1}}{2j+1} .
\]
\begin{center}
\begin{tabular}{cccccc}
\hline\hline
$l$ & $u$ & $10^6\,r(l)$ & $10^6\,r(u)$ &\ bound for $h'$\ & bound for $10^6\,[h(l)-L_{20}(v)]$\\ \hline
$0.215430$&$0.215431$&$(0.14,\,0.15)$&$(-0.73,\,-0.72)$&$-4.64$&$-8$\\
$0.560895$&$0.560896$&$(0.09,\,0.10)$&$(-0.48,\,-0.47)$&$-1.78$&$-19$\\
\hline\hline
\end{tabular}
\end{center}
By the signs of $r$, there is a root of $r$ in each of the two intervals, one between them, and one between the second interval and $1$. These are all roots of the quartic $r$. Hence $F$ increases up to the first root, and its local maxima in $(0,1)$ are attained at the first and at the third root, which lie in the two intervals. The bound for $h'$ is obtained by substituting $u$ in its positive terms and $l$ in its negative terms. It shows that $h$ decreases on both intervals. Moreover, $\ln u=-2\sum_{j\ge0}v^{2j+1}/(2j+1)<-L_{20}(v)$. Therefore, on either interval,
\begin{equation}\label{eq:scalar-max}
 F(z)\le h(l)+\ln u<h(l)-L_{20}(v)<-8\times10^{-6}.
\end{equation}
Beyond the fourth root $F$ increases to $F(1)=0$, because $h(1)=0$. Hence $F<0$ on $(0,1)$. Finally, multiplying $h(z)\le-\ln z$ by $z$ and summing over the positive eigenvalues of $\sigma$ gives $3.075-g(\sigma)\le S(\sigma)$, since $\sum_zz\,h(z)=3.075\,\Tr\sigma-\sum_ka_k\Tr\sigma^k$.
\end{proof}

\subsubsection*{The SDP relaxation: proof of Proposition~\ref{prop:sdp}}

We use the notation of Proposition~\ref{prop:criterion}: $L:\C^k\to\mc H$ is an isometric encoder, $P=LL^\dagger$ is the projection onto the code, $E_\alpha$ are the Kraus operators of the noise, and $K_\alpha=E_\alpha L$.

\emph{The operator $F$.} Let $B_{\alpha\beta}=L^\dagger E_\alpha^\dagger E_\beta L$ be the compressed error products, which represent the operators $PE_\alpha^\dagger E_\beta P$ on the code. Let $f(t)=\sum_{j=1}^rb_jt^j$, and let $C_j$ be the Hermitian part of the compression to $\Sym^r(\C^k)$ of
\begin{equation}\label{eq:compressed-errors}
 \sum_{\alpha_1,\ldots,\alpha_j}\Bigl(\bigotimes_{s=1}^{j}B_{\alpha_s\alpha_{s+1}}\Bigr)\otimes\mb I^{\otimes(r-j)},\qquad\alpha_{j+1}=\alpha_1 .
\end{equation}
For a unit vector $x$, the expectation of this operator in $x^{\otimes r}$ is the sum of the products of the overlaps $\langle K_{\alpha_s}x,K_{\alpha_{s+1}}x\rangle$ around the cycle, which is $\Tr G_x^j$. Hence
\begin{equation}\label{eq:supp-F}
 F=\sum_{j=1}^rb_jC_j\qquad\text{satisfies}\qquad\bra{x^{\otimes r}}F\ket{x^{\otimes r}}=\Tr f(G_x)\quad\text{for every unit vector }x .
\end{equation}
For $n\ge r$ let $\Pi_n$ be the projection onto $\Sym^n(\C^k)$, let $w_n=\binom{n+k-1}{k-1}$ be its rank, and let $F_n=\Pi_n(F\otimes\mb I^{\otimes(n-r)})\Pi_n$. Let $\iota_n$ be the inclusion of $\Sym^n(\C^k)$ into $\C^k\otimes\Sym^{n-1}(\C^k)$, and
\begin{equation}\label{eq:supp-gamma}
 \Gamma_n(X)=(\iota_nX\iota_n^\dagger)^{T_1},\qquad\Gamma_n^*(Y)=\iota_n^\dagger\,Y^{T_1}\iota_n,\qquad\Tr[Y\,\Gamma_n(X)]=\Tr[\Gamma_n^*(Y)\,X],
\end{equation}
where $T_1$ is the transpose of the first factor. The operator $X$ acts on $\Sym^n(\C^k)$, and $Y$ acts on $\C^k\otimes\Sym^{n-1}(\C^k)$.

\emph{Relaxation.} For a unit vector $x$, the projection $X_x=\ket{x^{\otimes n}}\bra{x^{\otimes n}}$ satisfies
\begin{equation}\label{eq:pure-ppt}
 \Gamma_n(X_x)=\ket{\bar x}\bra{\bar x}\otimes\ket{x^{\otimes(n-1)}}\bra{x^{\otimes(n-1)}}\ge0,\qquad\Tr(F_nX_x)=\bra{x^{\otimes r}}F\ket{x^{\otimes r}}=\Tr f(G_x).
\end{equation}
Hence $X_x$ is a feasible point of \eqref{eq:primal}, which gives the first inequality in \eqref{eq:complete}.

\emph{Duality.} Let $Y\ge0$ satisfy \eqref{eq:dual}, and let $X$ be a feasible point of \eqref{eq:primal}. Then
\begin{equation}\label{eq:supp-weak}
 \Tr(F_nX)-\ell=\Tr[(F_n-\ell\,\mb I)X]\ \ge\ \Tr[\Gamma_n^*(Y)\,X]=\Tr[Y\,\Gamma_n(X)]\ \ge\ 0,
\end{equation}
hence $\ell_n\ge\ell$. This is weak duality: the dual SDP maximizes $\ell$ subject to $Y\ge0$ and \eqref{eq:dual}. Its optimal value is $\ell_n$, and it is attained. Indeed, by Slater's condition it suffices that \eqref{eq:primal} has a feasible point for which both $X$ and $\Gamma_n(X)$ are positive definite, and $X=\Pi_n/w_n$ is such a point. To see this, let $\mathrm d\varphi$ be the uniform probability measure on the unit sphere of $\C^k$, so that $\Pi_n=w_n\int(\ket\varphi\bra\varphi)^{\otimes n}\mathrm d\varphi$. Then $\Gamma_n(\Pi_n)=w_n\int\ket{\bar\varphi}\bra{\bar\varphi}\otimes(\ket\varphi\bra\varphi)^{\otimes(n-1)}\mathrm d\varphi$. If a vector $v$ in $\C^k\otimes\Sym^{n-1}(\C^k)$ is orthogonal to all vectors $\bar\varphi\otimes\varphi^{\otimes(n-1)}$, then $\langle v|\bar\varphi\otimes\varphi^{\otimes(n-1)}\rangle$, which is a polynomial in $\bar\varphi$ and $\varphi$ whose coefficients are positive multiples of the complex conjugates of the coordinates of $v$, vanishes identically, so $v=0$. Therefore $\ell_n\ge\ell$ if and only if there is an operator $Y\ge0$ with \eqref{eq:dual}.

\emph{Sums of squares.} Let $Y\ge0$ satisfy \eqref{eq:dual}, and write $F_n-\ell\,\mb I-\Gamma_n^*(Y)=\sum_a\ket{z_a}\bra{z_a}$ and $Y=\sum_b\ket{y_b}\bra{y_b}$. Taking the expectation in $x^{\otimes n}$, we obtain for every $x\in\C^k$
\begin{equation}\label{eq:supp-sos}
 \|x\|^{2(n-r)}\,\bra{x^{\otimes r}}F\ket{x^{\otimes r}}-\ell\,\|x\|^{2n}=\sum_a\bigl|\langle z_a|x^{\otimes n}\rangle\bigr|^2+\sum_b\bigl|\langle y_b|\bar x\otimes x^{\otimes(n-1)}\rangle\bigr|^2 .
\end{equation}
On the unit sphere the left-hand side is $\Tr f(G_x)-\ell$. The terms of the first sum are squared moduli of polynomials of degree $n$ in $x$, and those of the second sum are squared moduli of polynomials which are linear in $\bar x$ and of degree $n-1$ in $x$. Thus a feasible point of the dual SDP gives a sum-of-squares representation of $\Tr f(G_x)-\ell$, which proves \eqref{eq:one-test} and can be checked without solving any optimization problem. Without the second sum, the existence of such an identity for large $n$ is Quillen's theorem on positive Hermitian forms~\cite{Quillen1968}.

\emph{Completeness.} The second inequality in \eqref{eq:complete} is a consequence of the quantum de Finetti theorem for states on the symmetric subspace~\cite{ChristandlKoenigMitchisonRenner2007}. We include the short argument, which gives the constant in \eqref{eq:complete}. Let $X$ be a state on $\Sym^n(\C^k)$, let $\xi=\Tr_{n-r}X$ be its reduced state on $r$ tensor factors, and let $\delta=w_{n-r}/w_n$. For a unit vector $\varphi$ let $P_\varphi=(\ket\varphi\bra\varphi)^{\otimes r}$ and
\[
 \rho_\varphi=w_{n-r}\,\Tr_{n-r}\bigl[\bigl(\mb I^{\otimes r}\otimes(\ket\varphi\bra\varphi)^{\otimes(n-r)}\bigr)X\bigr]\ \ge\ 0 .
\]
Since $X=(\mb I^{\otimes r}\otimes\Pi_{n-r})X=\Pi_nX$,
\[
 \int\rho_\varphi\,\mathrm d\varphi=\xi,\qquad
 \int P_\varphi\,\rho_\varphi\,\mathrm d\varphi=w_{n-r}\Tr_{n-r}\Bigl[\int(\ket\varphi\bra\varphi)^{\otimes n}\mathrm d\varphi\;X\Bigr]=\delta\,\xi ,
\]
and likewise $\int\rho_\varphi P_\varphi\,\mathrm d\varphi=\delta\,\xi$. Let $\tau'=\int P_\varphi\rho_\varphi P_\varphi\,\mathrm d\varphi$. Expanding the product, we find
\[
 \int(\mb I-P_\varphi)\,\rho_\varphi\,(\mb I-P_\varphi)\,\mathrm d\varphi=(1-2\delta)\,\xi+\tau'=:\alpha\ \ge\ 0,\qquad\Tr\tau'=\delta,\qquad\Tr\alpha=1-\delta .
\]
Now $\tau=\tau'/\delta$ is a mixture of the product states $P_\varphi$ with the probability density $\delta^{-1}\bra{\varphi^{\otimes r}}\rho_\varphi\ket{\varphi^{\otimes r}}$, and
\begin{equation}\label{eq:supp-definetti}
 \tau-\xi=\frac{\alpha-(1-\delta)\,\xi}{\delta},\qquad\text{hence}\qquad\|\tau-\xi\|_1\le\frac{2\,(1-\delta)}{\delta},
\end{equation}
where $\|\cdot\|_1$ is the trace norm. Since $\Tr(F_nX)=\Tr(F\xi)$ and $\Tr(F\tau)$ is an average of the numbers $\bra{\varphi^{\otimes r}}F\ket{\varphi^{\otimes r}}$,
\begin{equation}\label{eq:supp-complete}
 \min_{\|x\|=1}\Tr f(G_x)\le\Tr(F\tau)\le\Tr(F_nX)+\frac{2\,(1-\delta)}{\delta}\,\|F\| .
\end{equation}
Finally,
\[
 \delta=\prod_{i=1}^{k-1}\Bigl(1-\frac r{n+i}\Bigr)\ \ge\ 1-\frac{(k-1)\,r}{n+1}\ \ge\ 1-\frac{kr}n .
\]
If $kr/n\le\frac12$, then $2(1-\delta)/\delta\le4kr/n$. Otherwise $4kr/n>2$, and the difference of two expectations of $F$ is at most $2\|F\|$. Taking for $X$ a minimizer of \eqref{eq:primal} gives the second inequality in \eqref{eq:complete}. The constraint $\Gamma_n(X)\ge0$ is not used in this argument. It improves the bound $\ell_n$ at a fixed level $n$, and in our example it is necessary, see Section~\ref{subsec:supp-numerics}.

\emph{Consequences.} Suppose that $\Tr f(G_x)>\ell$ for every unit vector $x$. By \eqref{eq:complete} and by duality, there is an operator $Y\ge0$ with \eqref{eq:dual} for every level $n$ with $4kr\,\|F\|\le n\,[\min_x\Tr f(G_x)-\ell]$. Thus the condition \eqref{eq:one-test} of Proposition~\ref{prop:criterion}, whenever it holds with strict inequality, has a proof which consists of an operator $Y\ge0$ and of the verification of the matrix inequality \eqref{eq:dual}. This holds for every code, for every noise and for every polynomial $f$, and it is the general mechanism behind Lemma~\ref{lem:sdpbound}. The level which this bound guarantees is far too large for computations, and it is not needed in our example, where the lowest level $n=r$ suffices. The values $\ell_n$ are nondecreasing in $n$, because the partial trace over the last tensor factor maps a feasible point of the level $n+1$ to a feasible point of the level $n$ with the same value. In contrast to a bound on the defect, the test \eqref{eq:dual} permits large pairwise overlaps of the error images.

\emph{Symmetry.} Let $D$ be a unitary on $\C^k$ with $\Tr f(G_{Dx})=\Tr f(G_x)$ for every $x$. For example, this holds if $\mc M(D\rho D^\dagger)=Y_D\,\mc M(\rho)\,Y_D^\dagger$ with a unitary $Y_D$, since the positive eigenvalues of $G_x$ are those of $\mc M(\ket x\bra x)$. An operator on $\Sym^r(\C^k)$ is determined by its expectations in the vectors $x^{\otimes r}$, hence $F$ commutes with $D^{\otimes r}$ and $F_n$ commutes with $D^{\otimes n}$. Moreover,
\begin{equation}\label{eq:supp-sym}
\begin{aligned}
 \Gamma_n\bigl(D^{\otimes n}XD^{\otimes n\dagger}\bigr)&=\bigl(\bar D\otimes D^{\otimes(n-1)}\bigr)\,\Gamma_n(X)\,\bigl(\bar D\otimes D^{\otimes(n-1)}\bigr)^\dagger,\\
 \Gamma_n^*\bigl((\bar D\otimes D^{\otimes(n-1)})^\dagger\,Y\,(\bar D\otimes D^{\otimes(n-1)})\bigr)&=D^{\otimes n\dagger}\,\Gamma_n^*(Y)\,D^{\otimes n},
\end{aligned}
\end{equation}
where the second identity follows from the first one by \eqref{eq:supp-gamma}. Hence, for a finite group of such unitaries, the averages of a feasible $X$ and of a feasible $Y$ over the group are feasible with the same values, and both programs can be restricted to invariant operators. If the invariant operators have a block structure, the SDP splits into small blocks. The remainder of this section carries this out for our code, where the group consists of the 625 Weyl displacements of $\C^5\otimes\C^5$.

\subsubsection*{The SDP for our code}

Let $\mc H_5=\Sym^5(\C^{25})$ be the symmetric subspace of the fifth tensor power of the input space $\C^5\otimes\C^5$, and let $P_{\rm sym}$ be the projection onto it. Its dimension is $\binom{29}5=118\,755$. For a permutation $\pi$ of five letters let $V_\pi^B$ be the operator on $(B\otimes E)^{\otimes5}$ which permutes the five systems $B$ and leaves the five systems $E$ fixed. Let $\mc C_k$ be the conjugacy class of the $k$-cycles, so that $|\mc C_k|=10,20,30,24$ for $k=2,3,4,5$, and define
\begin{equation}\label{eq:class}
 H_B=\sum_{k=2}^5\frac{a_k}{|\mc C_k|}\sum_{\pi\in\mc C_k}V_\pi^B,\qquad
 M=\frac16\sum_{i=0}^5P_{\rm sym}\bigl(U_i^{\otimes5}\bigr)^\dagger H_B\,U_i^{\otimes5}P_{\rm sym},
\end{equation}
where $M$ is regarded as an operator on $\mc H_5$.

\begin{lemma}[Moment operator]\label{lem:lift}
The operator $M$ is Hermitian and satisfies \eqref{eq:lift} for every unit vector $x\in\C^5\otimes\C^5$. Moreover, $M$ commutes with $D^{\otimes5}$ for every product $D=W(q,p)\otimes W(q',p')$ of Weyl operators.
\end{lemma}

\begin{proof}
The class $\mc C_k$ contains the inverse of each of its elements, hence $H_B$ is Hermitian. For a state $\sigma$ and a $k$-cycle $\pi$ we have $\Tr[\sigma^{\otimes5}V_\pi]=\Tr\sigma^k$, since each fixed point contributes the factor $\Tr\sigma=1$. The state of the five systems $B$ in the vector $U_i^{\otimes5}x^{\otimes5}$ is $\sigma_i(x)^{\otimes5}$. Therefore the expectation of $(U_i^{\otimes5})^\dagger H_BU_i^{\otimes5}$ in $x^{\otimes5}$ is $g(\sigma_i(x))$, and the average over $i$ is \eqref{eq:lift}. By Lemma~\ref{lem:covariance}, $U_iDU_i^\dagger$ is a product $D_B\otimes D_E$ of Weyl operators, and $D_B^{\otimes5}\otimes D_E^{\otimes5}$ commutes with $V_\pi^B$. Hence $D^{\otimes5}$ commutes with each term of \eqref{eq:class}, and with $P_{\rm sym}$.
\end{proof}

All elements of a class have the same compression to $\mc H_5$, because a simultaneous permutation of the systems $B$ and $E$ commutes with $U_i^{\otimes5}$ and acts trivially on $\mc H_5$. The definition \eqref{eq:class} with the class averages uses $10+20+30+24=84$ permutations and makes the Hermiticity evident.

\emph{The operator $F$ for our code.} We show that the SDP \eqref{eq:sdp} of Lemma~\ref{lem:sdpbound} is the lowest level of \eqref{eq:primal} for the code of the Letter. For the Kraus operators $K_{i,u}$ of $\mc N$, the compressed error products are
\[
 K_{i,u}^\dagger K_{i',v}=\frac{\delta_{i,i'}}6\;U_i^\dagger\bigl(\mb I_B\otimes\ket u\bra v\bigr)U_i .
\]
Around a cycle of length $j$ in \eqref{eq:compressed-errors} all flags must coincide, and the sum over the labels of $E$ produces a cyclic permutation of $j$ systems $E$. On the symmetric subspace its compression is equal to that of the inverse cycle of the systems $B$, since the simultaneous cycle acts trivially. The factor $6^{1-j}$ from the normalization of the Kraus operators cancels the factor $6^{j-1}$ in $h(6t)$. Thus, for $f(t)=t\,[\ln6+h(6t)]=\sum_jb_jt^j$, we have $k=25$, $r=5$ and
\begin{equation}\label{eq:supp-FM}
 F=\sum_{j=1}^5b_jC_j=(\ln6+3.075)\,\mb I-M .
\end{equation}
Let $\iota=\iota_5$ and $\Gamma=\Gamma_5$ be the maps \eqref{eq:supp-gamma} for $k=25$ and $n=r=5$, so that $\Gamma^*(Y)=\iota^\dagger Y^{T_1}\iota$ for an operator $Y$ on $\C^{25}\otimes\Sym^4(\C^{25})$. By \eqref{eq:supp-FM}, the value of \eqref{eq:primal} at the level $n=5$ is $\ell_5=\ln6+3.075-\lambda_5$, where $\lambda_5$ is the value of \eqref{eq:sdp}, and for $\ell=\ln6+0.805289$ the dual condition \eqref{eq:dual} is \eqref{eq:dualsol}. If $Y\ge0$ satisfies \eqref{eq:dualsol}, then \eqref{eq:supp-weak} reads
\begin{equation}\label{eq:supp-duality}
 \Tr(MX)\le\Tr\bigl[\bigl(M+\Gamma^*(Y)\bigr)X\bigr]\le2.269711
\end{equation}
for every feasible point $X$ of \eqref{eq:sdp}. In particular, by \eqref{eq:pure-ppt} and \eqref{eq:lift}, this holds for $X=\ket{x^{\otimes5}}\bra{x^{\otimes5}}$ with a unit vector $x$. Hence Lemma~\ref{lem:sdpbound} follows from the existence of an operator $Y\ge0$ with \eqref{eq:dualsol}. The remainder of this section reduces this condition by symmetry and describes such an operator. Both SDPs are large: $X$ has the order $118\,755$, and $Y$ has the order $25\binom{28}4=511\,875$.

\subsubsection*{Symmetry reduction to 625 sectors}

The SDP \eqref{eq:sdp} and its dual are invariant under the 625 Weyl displacements of the input space $\C^5\otimes\C^5$. We use this symmetry, as described above for a general code, to reduce the dual condition \eqref{eq:dualsol} to 625 matrix inequalities of the orders 195 and 190. From here on, $a,b,c$ denote elements of $\Lambda=\F^2$, and $a\cdot b$ is the standard bilinear form on $\Lambda$ with values in $\F$. For $\gamma=(q,p)\in\Lambda^2$ let $D_\gamma=W(q_1,p_1)\otimes W(q_2,p_2)$ be the corresponding Weyl operator on $\C^5\otimes\C^5$.

\emph{Sectors.} We identify the basis vector $\ket{r,h}$ with the site $(r,h)\in\Lambda$. An orthonormal basis of $\mc H_5$ consists of the vectors $\ket\alpha$, where $\alpha$ is a multiset of five sites and $\ket\alpha$ is the normalized sum of the different orderings of $\alpha$. The operator $D_\gamma^{\otimes5}$ multiplies $\ket\alpha$ by a phase which depends on the sum of the five sites and translates all sites by $q$. Since $5q=0$, translations preserve the sum. For $\nu=(a,b)\in\Lambda^2$ let $\mc H_\nu$ be the span of the vectors
\begin{equation}\label{eq:supp-sector}
 \ket{\alpha;b}=\frac1{5\sqrt{h_\alpha}}\sum_{c\in\Lambda}\omega^{b\cdot c}\,\ket{\alpha+c},
\end{equation}
where $\alpha$ has the sum $a$, $h_\alpha$ is the number of translations which fix $\alpha$, and $b\cdot c=0$ for all these translations. Taking one $\alpha$ from each orbit of the translations gives an orthonormal basis of $\mc H_\nu$. We write $Z_\nu$ for the isometry from the coordinate space of this basis onto $\mc H_\nu$, and $\Pi_\nu=Z_\nu Z_\nu^\dagger$.

\begin{lemma}[Sectors]\label{lem:sectors}
The operators $D_\gamma^{\otimes5}$ commute, and $\mc H_5$ is the orthogonal sum of their 625 joint eigenspaces $\mc H_\nu$, on which $D_\gamma^{\otimes5}$ has the eigenvalue $\omega^{p\cdot a-q\cdot b}$. The sector $\nu=(0,0)$ has dimension 195 and the other sectors have dimension 190.
\end{lemma}

\begin{proof}
By \eqref{eq:supp-product}, two operators $D_\gamma$ commute up to a power of $\omega$, and the fifth power of this phase is one. Hence the operators $D_\gamma^{\otimes5}$ commute. The phase of $D_\gamma^{\otimes5}$ on $\ket\alpha$ is $\omega^{p\cdot a}$, and the translation by $q$ multiplies \eqref{eq:supp-sector} by $\omega^{-b\cdot q}$, so the joint eigenspaces are the spaces $\mc H_\nu$.

For the dimensions, let $n_a$ be the number of multisets with the sum $a$. For $q=0$ and $p\ne0$, the operator $D_\gamma$ has each fifth root of unity five times as an eigenvalue, so the trace of $D_\gamma^{\otimes5}$ on $\mc H_5$ is the coefficient of $y^5$ in $(1-y^5)^{-5}$, which is 5. Hence $n_a=[118755+5\,(25\,\delta_{a,0}-1)]/25$, that is, $n_0=4755$ and $n_a=4750$ for $a\ne0$. A multiset of five sites is fixed by a translation $c\ne0$ if and only if it is a line $\{x,x+c,\ldots,x+4c\}$. There are 30 lines, each of them is fixed by five translations, and their sum is $0$. Thus for $a\ne0$ there are $4750/25=190$ orbits, each of which contributes one vector to $\mc H_{a,b}$ for every $b$. For $a=0$ there are $4725/25=189$ orbits of 25 multisets and six orbits of lines, one for each direction. A line with the direction $c$ contributes to $\mc H_{0,b}$ if and only if $b\cdot c=0$, which holds for all six directions if $b=0$ and for exactly one direction if $b\ne0$.
\end{proof}

\emph{Symmetry of the SDP.} By Lemma~\ref{lem:lift}, $M$ commutes with $D_\gamma^{\otimes5}$, and by \eqref{eq:supp-sym} the map $X\mapsto D_\gamma^{\otimes5}XD_\gamma^{\otimes5\dagger}$ preserves the feasible set of \eqref{eq:sdp}. By Lemma~\ref{lem:sectors} and character orthogonality, the average of a feasible point $X$ over the 625 displacements is
\begin{equation}\label{eq:pinch}
 \bar X:=\frac1{625}\sum_{\gamma\in\Lambda^2}D_\gamma^{\otimes5}\,X\,D_\gamma^{\otimes5\dagger}=\sum_\nu\Pi_\nu X\,\Pi_\nu .
\end{equation}
It is feasible, and $\Tr(M\bar X)=\Tr(MX)$. Hence the SDP \eqref{eq:sdp} has the same value if $X$ is restricted to the operators which are block diagonal with respect to the sectors. Suppose that an operator $Y\ge0$ satisfies $Z_\nu^\dagger[M+\Gamma^*(Y)]Z_\nu\le2.269711\,\mb I$ for every sector $\nu$. Then, for every feasible point $X$,
\begin{equation}\label{eq:pinch-proof}
 \Tr(MX)=\Tr(M\bar X)\le\Tr\bigl[\bigl(M+\Gamma^*(Y)\bigr)\bar X\bigr]=\sum_\nu\Tr\bigl[\Pi_\nu\bigl(M+\Gamma^*(Y)\bigr)\Pi_\nu X\bigr]\le2.269711 ,
\end{equation}
where the first inequality holds because $\Tr[\Gamma^*(Y)\bar X]=\Tr[Y\,\Gamma(\bar X)]\ge0$. Thus only the diagonal blocks of $M+\Gamma^*(Y)$ enter the proof of Lemma~\ref{lem:sdpbound}. Lemma~\ref{lem:blocks} below shows that $\Gamma^*(Y)$ has no other blocks if $Y$ is invariant. Note that the average \eqref{eq:pinch} uses the Weyl operators of both input systems, whereas the 25 displacements in \eqref{eq:covariance} suffice for the Holevo information.

\emph{Moment blocks.} Let $M_\nu=Z_\nu^\dagger MZ_\nu$, and let $M_{0,\nu}$ be the block of the term $i=0$ in \eqref{eq:class}, without the weight $1/6$. To compute it, apply the permutation $U_0$ to each site, $(r,y)\mapsto(b,u)=(2r-y,y-r)$, permute the five retained labels according to each cycle with the discarded labels fixed, and undo $U_0$ by $(b,u)\mapsto(b+u,b+2u)$. For the other flags, note that $(\mb I\otimes J^i)^{\otimes5}$ maps the sector $\nu=(a_1,b_1,a_2,b_2)$, where the indices $1,2$ refer to the two input systems, onto the sector
\begin{equation}\label{eq:supp-labels}
 \nu_i=(a_1,b_1,a_2',b_2'),\qquad\binom{a_2'}{b_2'}=\begin{pmatrix}3&2\\4&3\end{pmatrix}^{i}\binom{a_2}{b_2}.
\end{equation}
This follows from \eqref{eq:supp-JW}, because the eigenvalue $\omega^{p\cdot a-q\cdot b}$ is preserved when $(q_2,p_2)$ and $(a_2,b_2)$ are transformed by the same matrix of determinant one. With the unitary matrices $T_{\nu,i}=Z_{\nu_i}^\dagger(\mb I\otimes J^i)^{\otimes5}Z_\nu$ we obtain
\begin{equation}\label{eq:new-moment}
 M_\nu=\frac16\sum_{i=0}^5T_{\nu,i}^\dagger\,M_{0,\nu_i}\,T_{\nu,i} .
\end{equation}
The matrix elements of $M_{0,\nu}$ and $T_{\nu,i}$ in the basis \eqref{eq:supp-sector} are computed as follows. Let
\[
 N_\alpha=\frac{25\cdot5!}{h_\alpha\prod_{j\in\Lambda}n_j!}
\]
be the number of ordered words in the orbit of $\alpha$, where $n_j$ is the multiplicity of the site $j$ in $\alpha$. Start with one ordered word in the orbit of $\alpha$ and sort each output word. If it is $\beta+c$ for the representative $\beta$ of an orbit in the target sector with the label $b'$, multiply its amplitude by $\omega^{-b'\cdot c}\sqrt{N_\alpha/N_\beta}$ and add it to the entry $(\beta,\alpha)$. Indeed, the target vector contributes $\omega^{-b'\cdot c}/\sqrt{N_\beta}$, and all $N_\alpha$ source words, which have modulus $1/\sqrt{N_\alpha}$ in the source vector, give equal contributions by permutation invariance and by the character law. In $T_{\nu,i}$ the sum of the target fixes the fifth Fourier index, which leaves at most $5^4$ terms for each entry.

\emph{Coordinates on the cut.} The space $\Sym^4(\C^{25})$ has the basis $\ket\theta$, where $\theta$ is a multiset of four sites. Since $4$ is invertible in $\F$, the mean $c=\frac14\sum\theta$ is defined, and $\theta-c$ is a multiset with mean zero. Let $\mc W$ be the span of the $\binom{28}4/25=819$ multisets of four sites with mean zero. Then $\Sym^4(\C^{25})\cong\ell^2(\Lambda)\otimes\mc W$ by $\ket\theta\mapsto\ket c\otimes\ket{\theta-c}$. Thus a vector in $\C^{25}\otimes\Sym^4(\C^{25})$ is described by the site of the first tensor factor, the mean of the other four, and a vector in $\mc W$.

\begin{lemma}[The inclusion on a sector]\label{lem:cut}
Let $\nu=(a,b)$. Then
\begin{equation}\label{eq:supp-omega}
 \iota Z_\nu=\ket{\Omega_\nu}\otimes P_\nu,\qquad\ket{\Omega_\nu}=\frac15\sum_{r\in\Lambda}\omega^{b\cdot r}\,\ket r\otimes\ket{r-a},
\end{equation}
where the two factors of $\ket{\Omega_\nu}$ are the site of the first tensor factor and the mean of the other four, and $P_\nu$ is the isometry into $\mc W$ with
\begin{equation}\label{eq:supp-iota}
 P_\nu\ket{\alpha;b}=\sum_j\omega^{-b\cdot j}\sqrt{\frac{n_j}{5\,h_\alpha}}\ \ket{(\alpha\setminus\{j\})-j+a}.
\end{equation}
The sum is over the different sites $j$ in $\alpha$, and $n_j$ is the multiplicity of $j$ in $\alpha$.
\end{lemma}

\begin{proof}
Under the inclusion of $\Sym^5(\C^{25})$ into $\C^{25}\otimes\Sym^4(\C^{25})$, $\ket\alpha=\sum_j\sqrt{n_j/5}\,\ket j\otimes\ket{\alpha\setminus\{j\}}$. We insert this into \eqref{eq:supp-sector} and write $r=j+c$ for the first site of $\alpha+c$. The mean of the other four sites is $\frac14(a-j)+c=j-a+c=r-a$, because $\frac14=-1$, and their multiset with mean zero is $(\alpha\setminus\{j\})+c-(r-a)=(\alpha\setminus\{j\})-j+a$, which does not depend on $r$. The phase is $\omega^{b\cdot c}=\omega^{b\cdot r}\omega^{-b\cdot j}$. This gives \eqref{eq:supp-omega} and \eqref{eq:supp-iota}. Since $\iota$ is an isometry and $\ket{\Omega_\nu}$ is a unit vector, $P_\nu$ is an isometry.
\end{proof}

\emph{The partial transpose.} For the site $x_1$ of the first tensor factor and the mean $c$ of the other four we use the coordinates $\mu=(x_1+c)/2$ and $d=x_1-c$, which identify $\ell^2(\Lambda)\otimes\ell^2(\Lambda)$ with $\ell^2(\Lambda)_\mu\otimes\ell^2(\Lambda)_d$. Let $L_\nu$ be the Hermitian operator on $\ell^2(\Lambda)_d$ with
\begin{equation}\label{eq:supp-K}
 L_\nu\ket d=\tfrac15\,\omega^{b\cdot(d-a)}\,\ket{2a-d},\qquad\nu=(a,b).
\end{equation}
It has 25 nonzero entries of modulus $1/5$, so $\|L_\nu\|_2=1$.

\begin{lemma}[Invariant dual operators]\label{lem:blocks}
Let $C$ be an operator on $\ell^2(\Lambda)_d\otimes\mc W$ and $Y=\mb I_\mu\otimes C/5$. Then $Y$ commutes with $\bar D_\gamma\otimes D_\gamma^{\otimes4}$ for every $\gamma\in\Lambda^2$, and every operator on $\C^{25}\otimes\Sym^4(\C^{25})$ with this property has this form. Moreover, $\Gamma^*(Y)$ commutes with $D_\gamma^{\otimes5}$, so it is block diagonal with respect to the sectors:
\begin{equation}\label{eq:supp-Xi}
 \Gamma^*(Y)=\sum_\nu Z_\nu\,\Xi_\nu(C)\,Z_\nu^\dagger,\qquad
 \Xi_\nu(C)=P_\nu^\dagger\Bigl(\sum_{d,d'\in\Lambda}\overline{(L_\nu)_{dd'}}\;C_{dd'}\Bigr)P_\nu ,
\end{equation}
where $C_{dd'}$ are the blocks of $C$, which act on $\mc W$. Finally, $Y\ge0$ if and only if $C\ge0$.
\end{lemma}

\begin{proof}
\emph{Invariance.} A Weyl displacement acts on a site $z\in\Lambda$ by $D_\gamma\ket z=\omega^{p\cdot(z+q/2)}\ket{z+q}$, where $\gamma=(q,p)$. Hence $D_\gamma^{\otimes4}$ maps the basis vector $\ket\theta$ of $\Sym^4(\C^{25})$ to $\omega^{p\cdot(\sum\theta+2q)}\ket{\theta+q}$, where $\sum\theta=4c=-c$. This shifts the mean $c$ by $q$ and leaves the multiset $\theta-c$ fixed. The complex conjugate operator maps $\ket{x_1}$ to $\omega^{-p\cdot(x_1+q/2)}\ket{x_1+q}$. Since $x_1+c=2\mu$, and since $d=x_1-c$ does not change, we obtain in the coordinates $\mu$, $d$ and $\mc W$
\begin{equation}\label{eq:supp-T}
 \bar D_\gamma\otimes D_\gamma^{\otimes4}=T_\gamma\otimes\mb I_d\otimes\mb I_{\mc W},\qquad
 T_\gamma\ket\mu=\omega^{-2p\cdot\mu-p\cdot q}\,\ket{\mu+q},
\end{equation}
where we used $3/2=-1$. Thus $T_\gamma$ is the Weyl displacement of $\ell^2(\Lambda)_\mu\cong\C^5\otimes\C^5$ with the label $(q,-2p)$, and all 625 displacements occur. By \eqref{eq:supp-twirl}, applied to both factors, an operator on $\ell^2(\Lambda)_\mu$ which commutes with all of them is a multiple of the identity. Hence the operators which commute with all $\bar D_\gamma\otimes D_\gamma^{\otimes4}$ are the operators $\mb I_\mu\otimes C/5$. Clearly $\mb I_\mu\otimes C\ge0$ if and only if $C\ge0$.

\emph{Block structure.} By the second identity in \eqref{eq:supp-sym}, $\Gamma^*(Y)$ commutes with $D_\gamma^{\otimes5}$ for every $\gamma$. Therefore it maps each joint eigenspace $\mc H_\nu$ of Lemma~\ref{lem:sectors} into itself, which is the first identity in \eqref{eq:supp-Xi} with $\Xi_\nu(C)=Z_\nu^\dagger\Gamma^*(Y)Z_\nu$.

\emph{The blocks.} Let $\xi,\xi'$ be coordinate vectors of the sector $\nu=(a,b)$. By Lemma~\ref{lem:cut},
\[
 \bra\xi Z_\nu^\dagger\Gamma^*(Y)Z_\nu\ket{\xi'}=\Tr\bigl[Y\,(\iota Z_\nu\,\xi'\xi^\dagger Z_\nu^\dagger\iota^\dagger)^{T_1}\bigr]
 =\tfrac15\,\Tr\Bigl[(\mb I_\mu\otimes C)\bigl((\ket{\Omega_\nu}\bra{\Omega_\nu})^{T_1}\otimes P_\nu\xi'\xi^\dagger P_\nu^\dagger\bigr)\Bigr].
\]
By \eqref{eq:supp-omega},
\[
 \bigl(\ket{\Omega_\nu}\bra{\Omega_\nu}\bigr)^{T_1}=\frac1{25}\sum_{r,s\in\Lambda}\omega^{b\cdot(r-s)}\,\ket{s}\bra{r}\otimes\ket{r-a}\bra{s-a}.
\]
In the coordinates $(\mu,d)$, the vector $\ket s\otimes\ket{r-a}$ has $\mu=(r+s-a)/2$ and $d=s-r+a$, and $\ket r\otimes\ket{s-a}$ has the same $\mu$ and $d=r-s+a$. Thus the mean stays fixed and $d$ becomes $2a-d$. Substituting $r=\mu+d/2$ and $s=\mu-d/2+a$, the phase is $\omega^{b\cdot(d-a)}$, hence
\[
 \bigl(\ket{\Omega_\nu}\bra{\Omega_\nu}\bigr)^{T_1}=\mb I_\mu\otimes L_\nu/5 .
\]
The trace over $\ell^2(\Lambda)_\mu$, which has dimension 25, cancels the two factors $1/5$, and we obtain $\Tr[C\,(L_\nu\otimes P_\nu\xi'\xi^\dagger P_\nu^\dagger)]$. Since $L_\nu$ is Hermitian, this is $\bra\xi\Xi_\nu(C)\ket{\xi'}$. The same computation for two different sectors $\nu=(a,b)$ and $\nu'=(a',b')$ confirms that the other blocks vanish: the operator $(\ket{\Omega_\nu}\bra{\Omega_{\nu'}})^{T_1}$ shifts $\mu$ by $(a'-a)/2$, so its partial trace over $\ell^2(\Lambda)_\mu$ vanishes for $a'\ne a$, and for $a'=a$ its entries carry the additional phase $\omega^{(b-b')\cdot\mu}$, whose sum over $\mu$ is zero for $b'\ne b$.
\end{proof}

\emph{The reduced dual SDP.} By Lemma~\ref{lem:blocks} and by the block decomposition $M=\sum_\nu Z_\nu M_\nu Z_\nu^\dagger$, an invariant operator $Y=\mb I_\mu\otimes C/5$ satisfies $Y\ge0$ and \eqref{eq:dualsol} if and only if
\begin{equation}\label{eq:supp-reduced}
 C\ge0\qquad\text{and}\qquad M_\nu+\Xi_\nu(C)\le2.269711\,\mb I\quad\text{for each of the 625 sectors }\nu .
\end{equation}
By duality and by the averaging argument above, the smallest number which can replace $2.269711$ in \eqref{eq:supp-reduced} is the value of the SDP \eqref{eq:sdp}. Thus the symmetry reduces the dual SDP, without loss, from an operator $Y$ of the order $511\,875$ and one inequality of the order $118\,755$ to a matrix $C$ of the order $25\cdot819=20\,475$ and 625 inequalities of the orders 195 and 190.

\subsubsection*{The dual solution}

The dual solution is a feasible point $Y$ of the dual SDP, given by a solution $C_*$ of \eqref{eq:supp-reduced} in the form of a Gram factorization. It is stored in terms of two real matrices of orders $25$ and $819$, which we denote by $O_1$ and $O_2$, and of 36 real rectangular matrices $F_0,\ldots,F_{35}$. The $25\cdot819$ pairs $(i,v)$ of a coordinate $i$ of $\ell^2(\Lambda)_d$ and a coordinate $v$ of $\mc W$ are split into 36 groups, as specified in Section~\ref{subsec:supp-numerics}, and $F_k$ acts on the coordinate subspace of the $k$-th group. Let
\begin{equation}\label{eq:supp-dualpoint}
 C_0=\bigoplus_{k=0}^{35}F_kF_k^\dagger,\qquad
 C_*=(O_1\otimes O_2)\,C_0\,(O_1\otimes O_2)^\dagger,\qquad
 Y=\mb I_\mu\otimes C_*/5 .
\end{equation}
Then $C_*\ge0$ and $Y\ge0$ for arbitrary factors $F_k$ and arbitrary matrices $O_1$ and $O_2$. In particular, we do not need that $O_1$ or $O_2$ is exactly orthogonal. Since the stored arrays have dyadic rational entries, $Y$ is specified exactly, and its positivity involves no rounding. By Lemma~\ref{lem:blocks}, the block of $\Gamma^*(Y)$ on the sector $\nu$ is $\Xi_\nu=\Xi_\nu(C_*)$. To avoid forming $C_*$, let $E=O_2^\dagger P_\nu$ and $L'=O_1^\dagger L_\nu O_1$. Then
\begin{equation}\label{eq:supp-contraction}
 \Xi_\nu=E^\dagger A\,E,\qquad A_{vw}=\sum_{i,j}\overline{L'_{ij}}\,(C_0)_{iv,jw},\qquad\|A\|_2\le\|L'\|_2\,\|C_0\|_2 ,
\end{equation}
where the bound for the norm follows from the Cauchy--Schwarz inequality. By \eqref{eq:supp-reduced}, the dual feasibility \eqref{eq:dualsol} of $Y$, which implies Lemma~\ref{lem:sdpbound}, is therefore equivalent to the finite statement
\begin{equation}\label{eq:supp-claim}
 M_\nu+\Xi_\nu\le2.269711\,\mb I\qquad\text{for each of the 625 sectors }\nu .
\end{equation}
The format of the data and the verification of \eqref{eq:supp-claim} are described in Section~\ref{subsec:supp-numerics}.

\subsection{Two-copy estimate}
\label{subsec:supp-two}

This section proves the two-copy estimate $s_2\le\ln5$ in \eqref{eq:two-bounds}: for the input $\Omega_2$ in \eqref{eq:seed}, the retained state is flat of rank five for every pair of flags, hence $R(V_2)=180$ in \eqref{eq:two-test}. It also proves the statements of the Letter on the message, on its decoding, and on the ordinary maximally entangled input.

\subsubsection*{A sufficient condition}

Consider a code with a uniform flag as in \eqref{eq:balance}, with the unitaries $U_i$ and the channel $\mc N(\rho)=\frac1m\sum_i\ket i\bra i\otimes\Tr_E(U_i\rho U_i^\dagger)$. Each splitting leaves an algebra $\mc A_i=U_i^\dagger\bigl(\mc B(B)\otimes\mb I_E\bigr)U_i$ of logical observables accessible to the receiver, where $\mc B(B)$ denotes the operators on $B$. Fix an antiunitary $\Theta=V\mathsf K$, where $\mathsf K$ is the complex conjugation in the basis of \eqref{eq:twisted}. The condition \eqref{eq:survival} states that for every $i,j$ there is a unitary $A$ with
\begin{equation}\label{eq:match}
 A=U_i^\dagger(a\otimes\mb I_E)U_i,\qquad\Theta A\Theta^{-1}=U_j^\dagger(b\otimes\mb I_E)U_j,\qquad a\ \text{has $d$ distinct eigenvalues}.
\end{equation}
Equivalently, the intersection $\Theta\mc A_i\Theta^{-1}\cap\mc A_j$ contains a unitary with $d$ distinct eigenvalues. Here $A$ may depend on both flags, whereas $\Theta$ is fixed in advance. Since $(A\otimes\bar A)\ket{\Omega_{\mb I}}=\ket{\Omega_{\mb I}}$, the operator $A\otimes V\bar AV^\dagger$ fixes $\ket{\Omega_V}$. Hence $a\otimes\mb I_E\otimes b\otimes\mb I_E$ fixes $(U_i\otimes U_j)\ket{\Omega_V}$, and the state of the two retained systems is supported on the eigenspace of $a\otimes b$ with the eigenvalue one. The operator $b$ has the same eigenvalues as $V\bar AV^\dagger$, which are the complex conjugates of those of $a$, and they are simple. Therefore this eigenspace has dimension $d$, and $R(V)\le m^2d$ for $\mc N$. Together with a one-copy estimate \eqref{eq:one-test} with $\ell>\ln m+\frac12\ln d$, this proves nonadditivity of the minimum output entropy, and \eqref{eq:twirl} suffices for the corresponding statement on the Holevo information.

\subsubsection*{Phases and the determinant}

\begin{lemma}[Flat states]\label{lem:flat}
Let $p$ be a prime, $D$ an $r\times s$ matrix over $\mb F_p$ of rank $t$, and let a unit vector have the amplitudes \eqref{eq:bilinear}. Then the state of the retained system has the entries
\begin{equation}\label{eq:supp-flat}
 \rho(z,z')=p^{-r}\,\mathbf 1\{D^{\T}(z-z')=0\}\,e^{2\pi\mathrm i[\phi(z)-\phi(z')]/p},
\end{equation}
and it is $p^{-t}$ times a projection of rank $p^t$.
\end{lemma}

\begin{proof}
The sum over $w$ of the product of the amplitude at $(z,w)$ and of the complex conjugate of the amplitude at $(z',w)$ contains the character $w\mapsto e^{2\pi\mathrm i(z-z')^{\T}Dw/p}$, whose sum is $p^s$ if $D^{\T}(z-z')=0$ and zero otherwise. This gives \eqref{eq:supp-flat}. Up to the diagonal unitary with the entries $e^{2\pi\mathrm i\phi(z)/p}$, $\rho$ is $p^{-r}$ times the indicator matrix of the cosets of the kernel of $D^{\T}$. These $p^t$ cosets have $p^{r-t}$ elements each, so the indicator matrix is $p^{r-t}$ times a projection of rank $p^t$.
\end{proof}

\emph{Amplitudes.} Fix the flags $i,j$ and $c\ne0$. By \eqref{eq:Ut}, the coefficient of $\ket b\otimes\ket u$ in $U_i\ket{r,h}$ is $\bra yJ^i\ket h$ if $(r,y)=(b+u,b+2u)$, and it vanishes otherwise. Hence the amplitude of $(U_i\otimes U_j)\ket{\Omega_c}$ at the retained labels $z=(b,b')^{\T}$ and the discarded labels $w=(u,u')^{\T}$ is
\begin{equation}\label{eq:amplitude}
 \frac1{25}\sum_{h\in\F}\bra{b+2u}J^i\ket h\,\omega^{ch(b'+u')}\ \sum_{k\in\F}\bra{b'+2u'}J^j\ket k\,\omega^{k(b+u)}
 =\frac{\epsilon_i\epsilon_j}{25}\,\omega^{e(z,w)},
\end{equation}
where, by Lemma~\ref{lem:gates},
\[
 e(z,w)=\alpha_i\Bigl[(b+2u)^2-\frac{c^2(b'+u')^2}2\Bigr]+c\beta_i(b+2u)(b'+u')
       +\alpha_j\Bigl[(b'+2u')^2-\frac{(b+u)^2}2\Bigr]+\beta_j(b'+2u')(b+u).
\]
With $4=-1$, the terms of $e(z,w)$ which contain one of $b,b'$ and one of $u,u'$ are $z^{\T}D_{ij}(c)w$ with the matrix \eqref{eq:mixed}, and the terms which contain only $b,b'$ are $(\alpha_i-\alpha_j/2)b^2+(c\beta_i+\beta_j)bb'+(\alpha_j-c^2\alpha_i/2)b'^2$. Thus the amplitudes have the form \eqref{eq:bilinear} with $p=5$ and $r=s=2$. The off-diagonal entries of $D_{ij}(c)$ multiply to $2c^2\beta_i^2+2\beta_j^2$, since the cross term is $5c\beta_i\beta_j=0$. Substituting $2\beta_i^2=\alpha_i^2+2$ and likewise for $j$ gives
\[
 \det D_{ij}(c)=(\alpha_i+\alpha_j)(c^2\alpha_i+\alpha_j)-c^2(\alpha_i^2+2)-(\alpha_j^2+2)=(1+c^2)(\alpha_i\alpha_j-2),
\]
which is \eqref{eq:det}. If both off-diagonal entries vanished, then $c\beta_i=-2\beta_j$ and $2c\beta_i=-\beta_j$, hence $3\beta_j=0$, which is impossible. By Lemma~\ref{lem:flat}, the retained state is therefore flat of rank five if $c=\pm2$ and maximally mixed if $c=\pm1$, for all 36 pairs of flags.

\subsubsection*{The message and its decoding}

\emph{The message.} For the input $\Psi_{mn}$ in \eqref{eq:psi}, the amplitude \eqref{eq:amplitude} with $c=2$ contains the additional factor $\omega^{nr-mk}$. Here $\omega^{nr}=\omega^{n(b+u)}$ adds $nb$ to the retained phase. The factor $\omega^{-mk}$ replaces $b+u$ by $b+u-m$ in the second sum of \eqref{eq:amplitude}, which adds $\alpha_jm(b+u)-\beta_jm(b'+2u')$ to the exponent, up to a constant. Thus the message adds $\lambda_{mn}^{\T}z$ with \eqref{eq:message} to the retained phase, and otherwise only a phase which depends on $w$. In the following $D=D_{ij}(2)$, $\lambda=\lambda_{mn}$, and
\begin{equation}\label{eq:retained}
 q(z)=\Bigl(\alpha_i-\frac{\alpha_j}2\Bigr)b^2+(2\beta_i+\beta_j)\,bb'+(\alpha_j-2\alpha_i)\,b'^2
\end{equation}
is the retained quadratic phase. By Lemma~\ref{lem:flat}, the state of $BB'$ for the flags $i,j$ is
\begin{equation}\label{eq:line-state}
 \rho_{ij}^{mn}(z,z')=\frac1{25}\,\mathbf 1\{D^{\T}(z-z')=0\}\;\omega^{q(z)-q(z')+\lambda^{\T}(z-z')}.
\end{equation}

\emph{Decoding.} Since $D$ has rank one, the kernel of $D^{\T}$ is a line $\F\delta$. Let $\eta=\nabla q(\delta)$ be the gradient of $q$ at $\delta$, computed in $\F$. Then $q(z+a\delta)-q(z)=a\,\eta^{\T}(z+a\delta/2)$ for $a\in\F$, and by \eqref{eq:weyl} the unitary $A=W(\delta_1,\eta_1)\otimes W(\delta_2,\eta_2)$ satisfies $A^a\ket z=\omega^{a\eta^{\T}(z+a\delta/2)}\ket{z+a\delta}$. Comparing with \eqref{eq:line-state}, we obtain
\begin{equation}\label{eq:supp-decoder}
 \rho_{ij}^{mn}=\frac1{25}\sum_{a\in\F}\omega^{a\lambda^{\T}\delta}A^a=\frac15\,\Pi_{-\lambda^{\T}\delta}(A),\qquad
 \Pi_s(A)=\frac15\sum_{a\in\F}\omega^{-as}A^a ,
\end{equation}
which is \eqref{eq:decoder}. Since $A^5=\mb I$ and $\Tr A^a=0$ for $a=1,\ldots,4$, the operator $\Pi_s(A)$ is the projection onto the eigenspace of $A$ with the eigenvalue $\omega^s$, and its rank is five.

\emph{The symbol.} Choose $(v,p)$ according to the difference of the flags:
\begin{center}
\begin{tabular}{lcccccc}
\hline\hline
$(j-i)\bmod 6$ &\ $0$\ &\ $1$\ &\ $2$\ &\ $3$\ &\ $4$\ &\ $5$\ \\ \hline
$(v,p)$ & $(0,1)$ & $(1,4)$ & $(1,3)$ & $(1,0)$ & $(1,2)$ & $(1,1)$\\
\hline\hline
\end{tabular}
\end{center}
Substitution in \eqref{eq:mixed} and \eqref{eq:retained} shows, for each of the 36 pairs, that
\begin{equation}\label{eq:supp-delta}
 \delta=\Bigl(v,\ \frac{p+\alpha_jv}{\beta_j}\Bigr)^{\T}\in\ker D^{\T},\qquad\eta_1=\frac p2,\qquad-\lambda_{mn}^{\T}\delta=pm-vn .
\end{equation}
Since $(v,p)\ne(0,0)$, the symbol $s=pm-vn$ is uniformly distributed for a uniformly distributed message. Hence each pair of flags gives five equiprobable orthogonal outputs for the uniform ensemble of the 25 inputs $\Psi_{mn}$, with the Holevo information $\ln5$. The first Weyl operator $W(v,p/2)$ is not the identity, so its five eigenvalues are simple. Neither is the second one, because the state of $B$ alone is maximally mixed.

\emph{Measurement.} The receiver measures $W(\delta_1,\eta_1)$ on $B$ and $W(\delta_2,\eta_2)$ on $B'$ and adds the exponents $s_1,s_2$ of the two eigenvalues $\omega^{s_1},\omega^{s_2}$. By \eqref{eq:supp-decoder}, $s_1+s_2=pm-vn$ with certainty. Both measurements are measurements in bases of single five-level systems. For $W(v,w)$ with $v=0$, the outcome $k$ of the computational basis gives the exponent $wk$. For $v\ne0$, the outcome $k$ of the basis $G^{w/v}F\ket k$ gives the exponent $-vk$, where $F$ is the Fourier transform with the entries $5^{-1/2}\omega^{yk}$ and $G\ket h=\omega^{h^2/2}\ket h$, because $F\ket k$ is an eigenvector of $W(v,0)$ with the eigenvalue $\omega^{-vk}$ and $G^{w/v}$ conjugates $W(v,0)$ to $W(v,w)$. For example, for $i=j=0$ we have $\delta=(0,1)^{\T}$ and $\eta=(3,0)^{\T}$, and the outcome $k$ of the computational basis of $B$ and the outcome $l$ of the Fourier basis of $B'$ give $3k-l=m$.

\emph{Surviving observables.} For $m=n=0$, \eqref{eq:supp-decoder} states that $a\otimes b$ with $a=W(\delta_1,\eta_1)$ and $b=W(\delta_2,\eta_2)$ fixes the state of $BB'$. Hence $a\otimes\mb I_E\otimes b\otimes\mb I_{E}$ fixes the pure state $(U_i\otimes U_j)\ket{\Omega_2}$. The pullbacks $A_1=U_i^\dagger(a\otimes\mb I_E)U_i$ and $A_2=U_j^\dagger(b\otimes\mb I_E)U_j$ therefore satisfy $(A_1\otimes A_2)\ket{\Omega_2}=\ket{\Omega_2}$, that is, $A_2V_2A_1^{\T}=V_2$ in the identification used in the proof of Proposition~\ref{prop:criterion}. This gives $A_2=V_2\overline{A_1}V_2^\dagger$, which is \eqref{eq:survival} with $A=A_1$, and $a$ has five distinct eigenvalues.

\emph{Preparation of the inputs.} Let $\ket{\varphi_c}=5^{-1/2}\sum_{t}\ket t\otimes\ket{ct}$ and $Z\ket t=\omega^t\ket t$. In \eqref{eq:psi}, the labels $r,h$ belong to the two systems of the first copy and $t,k$ to those of the second copy. Then
\begin{equation}\label{eq:bell}
 \ket{\Psi_{mn}}=Z_r^{\,n}\,Z_k^{-m}\,F_r\,F_t\ \ket{\varphi_1}_{k,r}\otimes\ket{\varphi_2}_{h,t},
\end{equation}
where the subscripts name the systems on which the gates act and on which the two Bell pairs are prepared. Each Bell pair connects the two copies, and all gates act on single systems. Since the labeled levels are basis states of five qubits, $\Psi_{mn}$ is a state of ten qubits.

\emph{Random coding.} Let the sender use $N$ pairs of copies of the channel and $M_0$ codewords, which are drawn independently and uniformly from the words of length $N$ over $\F^2$. The $\tau$-th letter $(m_\tau,n_\tau)$ of a codeword is sent with the input $\Psi_{m_\tau n_\tau}$ of the $\tau$-th pair. The receiver obtains the flags and the symbols $p_\tau m_\tau-v_\tau n_\tau$, and chooses a codeword which is consistent with all of them. Since $(v_\tau,p_\tau)\ne(0,0)$, a codeword other than the transmitted one is consistent with the $N$ symbols with probability $5^{-N}$. Hence the mean error probability is at most $(M_0-1)\,5^{-N}$, and some code is at least as good. With $M_0=\lfloor5^{(1-\varepsilon)N}\rfloor$ the rate is $(1-\varepsilon)\frac12\log_25$ bits per channel use, and the error probability tends to zero.

\subsubsection*{The ordinary maximally entangled input}

For $V=\mb I$, the vector $(U_i\otimes U_j)\ket{\Omega_{\mb I}}$ corresponds to the matrix $U_jU_i^{\T}/5=U_0(\mb I\otimes J^{i+j})U_0^\dagger/5$, since $J$ is symmetric and $U_0$ is real. Hence its amplitude at the retained labels $(b,b')$ and the discarded labels $(u,u')$ is
\begin{equation}\label{eq:plain}
 \tfrac15\,\mathbf 1\{b+u=b'+u'\}\,\bra{b'+2u'}J^{i+j}\ket{b+2u}.
\end{equation}
If $i+j=0$ modulo 6, this is $\frac15\delta_{b,b'}\delta_{u,u'}$, a product of maximally entangled states of $BB'$ and of $EE'$, so the state of $BB'$ is pure. If $i+j=3$ modulo 6, the additional constraint $b'+2u'=-(b+2u)$ makes $(u,u')$ a bijective function of $(b,b')$, so the matrix of amplitudes is $1/5$ times a permutation matrix. Otherwise rows with different $d=b'-b$ have disjoint supports, $u'=u-d$, and by Table~\ref{tab:gates} the exponent of the amplitude is $(\alpha+2\tau)(y^2-dy)+\alpha d^2/2$ with $y=b+2u$, $\alpha=\pm1$ and $\tau=\pm1$. Since $\alpha+2\tau\ne0$, two rows with the same $d$ and different $b$ differ by a nonconstant character of $u$. Hence all rows are orthogonal with equal norms. Thus six pairs of flags give pure states and the other thirty give $\mb I_{25}/25$, and the average entropy is $\frac{30}{36}\cdot2\ln5=\frac53\ln5$. For comparison, the product input $\ket{0,0}\otimes\ket{0,0}$ has the average entropy $\frac43\ln5$.

\subsection{Numerical verification}
\label{subsec:supp-numerics}

Three statements of the proof rest on a computation. The numerical constants in Theorem~\ref{thm:main} and the table in the proof of Proposition~\ref{prop:scalar} are computed with rational numbers. The inequalities \eqref{eq:supp-claim}, which prove Lemma~\ref{lem:sdpbound}, are verified for an explicit dual solution in integer arithmetic, with the bounds on rounding errors derived below. The remaining numbers in this section are not part of the proof, and we say so where they appear. The programs for these computations and a Lean formalization of the deduction of Theorem~\ref{thm:main} from Lemma~\ref{lem:sdpbound} are available online~\cite{Repository}.

\subsubsection*{Numerical constants in Theorem~\ref{thm:main}}

For $x=2$ and $x=5$ let $v=(x-1)/(x+1)$. The series $\ln x=2\sum_{j\ge0}v^{2j+1}/(2j+1)$, whose remainder after the term with $j=23$ is positive and less than $2v^{49}/[49\,(1-v^2)]$, gives
\[
 0.69314718<\ln2<0.69314719,\qquad1.60943791<\ln5<1.60943792 .
\]
Hence $\frac12\ln5<0.804719<0.805289$ and
\[
 2s_1-s_2\ \ge\ 2\cdot0.805289-1.60943792>0.001140,
\]
which is more than $0.001644$ bits. Moreover,
\[
 \frac{\chi_{\max}(\Phi)}{\ln2}=\frac{\ln5-s_1}{\ln2}<\frac{1.60943792-0.805289}{0.69314718}<1.160142,
 \qquad\frac12\log_25=\frac{\ln5}{2\ln2}>\frac{1.60943791}{2\cdot0.69314719}>1.160964 ,
\]
and the difference of the two rates is more than $0.000822$ bits per channel use. The classical capacity is at least $\frac12\chi_{\max}(\Phi\otimes\Phi)$~\cite{Holevo1998,SchumacherWestmoreland1997}, which is $\ln5-\frac12s_2\ge\frac12\ln5$.

\subsubsection*{Format and construction of the dual solution}

\emph{Integer data.} A dual solution \eqref{eq:supp-dualpoint} is stored as a NumPy archive of integer arrays, which contains the matrices $O_1$, $O_2$ and $F_0,\ldots,F_{35}$. The sites are ordered by the number $5r+h$, the multisets of mean zero in $\mc W$ are sorted and ordered lexicographically, and the four labels of a sector are ordered as $(a_1,b_1,a_2,b_2)$. Among the multisets with the sum $a$, the basis \eqref{eq:supp-sector} uses the first sorted representative of each orbit of the translations in the lexicographic order. The arrays \code{D} and \code{W}, divided by $2^{45}$, are the matrices $O_1$ and $O_2$. The pair $(i,v)$ belongs to the group $k=6k_1+k_2$, where
\[
 (k_1,k_2)=\tfrac12\bigl(\code{dc}_i+\code{wc}_v\bigr)\bmod6 .
\]
Both components of the numerator are even; they are divided by two before the reduction, and the labels $0,\ldots,5$ are used. The pairs of each group are ordered lexicographically, the arrays \code{F0} to \code{F35}, divided by $2^{30}$, are the factors $F_k$, and the resulting Gram blocks are embedded according to these pairs. All other entries of $C_0$ are zero. These rules define \eqref{eq:supp-dualpoint} exactly.

\emph{Construction.} The program \code{rebuild.py}~\cite{Repository} solves the reduced dual SDP \eqref{eq:supp-reduced} approximately. It runs 260 relaxed reflection steps in floating point arithmetic, with the target $2.269694$ and the relaxation parameter $0.91$, and uses the rotation symmetries of the six splittings during the search. It then factors the positive parts of the resulting blocks, rotates the columns of the factors by QR decompositions, rounds them to dyadic numbers, and writes the arrays in the format above. Floating point results depend on the platform, so the program can produce different arrays on different computers. Any such arrays enter the proof only through the verification below, which tests them directly and uses neither a symmetry between the sectors nor any convergence property of the search. As for every SDP, the proof needs a feasible point of the dual, not an optimal one.

\subsubsection*{Verification of the dual solution}

\emph{What is verified.} The inequalities \eqref{eq:supp-claim} are verified by exhibiting, for each sector, a positive semidefinite matrix which is close to $2.26971\,\mb I-M_\nu-\Xi_\nu$. Let $t=2.26971$ and $u=2^{-48}$. For each sector, the program \code{check.py}~\cite{Repository} computes approximations $\widehat M_\nu$ and $\widehat\Xi_\nu$ and proposes a lower triangular matrix $R_\nu$ with entries on the complex grid $u(\mathbb Z+\mathrm i\mathbb Z)$. It recomputes the product $R_\nu R_\nu^\dagger$ separately and checks that the real and imaginary parts of all entries of
\begin{equation}\label{eq:supp-residual}
 \widehat t\,\mb I-\widehat M_\nu-\widehat\Xi_\nu-\widehat{R_\nu R_\nu^\dagger}
\end{equation}
have magnitude at most $8192\,u=2^{-35}$. No accuracy of the proposed factorization is assumed. The following estimates bound the distance from this computed residual to the exact one. All errors are measured in the Frobenius norm $\|\cdot\|_2$, which also bounds the operator norm.

\emph{Matrix entries and products.} The entries of the matrices are sums of terms $\sqrt{n/d}\;\omega^j$ with integers $n,d$. For $j\ne0$, the squared real and imaginary parts of $\omega^j$ are $(3\mp\sqrt5)/8$ and $(5\pm\sqrt5)/8$, with the upper signs for $j=\pm1$. The program encloses $\sqrt5$ between consecutive multiples of $2^{-160}$ by an integer square root, multiplies each endpoint of the resulting interval for the squared component by $n/d$, takes the square root, and rounds to the nearest multiple of $u/16$, requiring that the two roundings agree. The signs are fixed by $j$. For $j=0$ only a rational radicand occurs. The terms are summed before the sum is rounded to the grid $u$. For at most 625 terms the complex error of an entry is at most $\sqrt2\,(625/32+1/2)\,u<30u$. The matrices in \eqref{eq:supp-iota} and \eqref{eq:supp-K} have at most five terms for each entry and an error below $u$.

The translations which fix a multiset act freely on its sites, so $h_\alpha\le5$ and $5\le N_\alpha\le3000$. The absolute sums before scaling are at most $53\sqrt{600}$ for the class averages and $625\sqrt{600/5^5}$ for a matrix $T_{\nu,i}$. Both fit into signed 64-bit integers after scaling by $2^{52}$, with an allowance for 625 roundings of half a unit. For each matrix product, the program checks that the components of the factors and of the rounded result are below $2^{57}$ in absolute grid units. It accumulates at most $2\cdot819$ real products for each component in signed 128-bit integers, where the absolute sum is below $2^{125}$. A single rounding of each component of an $m\times n$ result costs at most $\sqrt{mn}\,u$ in the Frobenius norm.

\emph{Error of the moment blocks.} Every initial matrix in \eqref{eq:new-moment} has an error of at most $f=30\cdot195\,u$. The exact matrices $T_{\nu,i}$ are unitary, and $\|M_{0,\nu}\|\le\sum_k|a_k|=52.7202<53$. Varying the middle factor, then the two outer factors, and accounting for the two products and for the final average, we obtain the error bound
\begin{equation}\label{eq:error-M}
 \delta_M=f(1+f)^2+53\,(2f+f^2)+(2+f)\,195\,u+195\,u .
\end{equation}

\emph{Error of the blocks of the dual term.} The computed entries of $O_1^\dagger O_1-\mb I$ and of $O_2^\dagger O_2-\mb I$ are bounded by $2^{-22}$ in magnitude. With $e_0=1.001$, the maximum row sum satisfies $1+819\,(2^{-22}+u)<e_0^2$, so the operator norms of $O_1$ and $O_2$ are at most $e_0$. There are 36 real Gram blocks of order at most 600. Rounding each real entry to within $u/2$ gives a total Frobenius error of at most $g_0=1800\,u$. Rounding the computed magnitudes of the entries up to multiples of $2^{-15}$ and summing their squares gives the verified bound $500$ for the Frobenius norm of the computed $C_0$, hence $\|C_0\|_2<501$.

Since $\sqrt{819\cdot195}<400$, $\|P_\nu\|=1$ and $\|L_\nu\|_2=1$, the errors of $E$ and $L'$ are bounded by
\[
 e_1=(800\,e_0+400)\,u,\qquad l_1=\bigl(50\,e_0^2+25\,(e_0+1)\bigr)\,u ,
\]
respectively, which allows $2u$ for each initial entry and one rounding for each product. It follows that $\|\widehat E\|<1.002$, $\|\widehat L'\|_2<1.003$ and $\|A\|_2\le501\,e_0^2<503$. Then \eqref{eq:supp-contraction} gives the two error bounds
\begin{equation}\label{eq:error-Xi}
 \delta_A=501\,l_1+1.003\,g_0+819\,u,\qquad
 \delta_\Xi=1.002^2\,\delta_A+503\,(2e_0+e_1)\,e_1+(400\cdot1.002+195)\,u .
\end{equation}
The three terms of $\delta_\Xi$ account for the change of $A$ with the computed outer factors fixed, for the change of both outer factors with the exact $A$, and for the rounding of the last two products.

\emph{Conclusion.} For a block of order at most 195, the checked residual \eqref{eq:supp-residual} has a norm of at most $390\cdot2^{-35}$. Rounding the last Gram product and $t$ costs at most $196\,u$. The rational bounds above give
\begin{equation}\label{eq:error-total}
 \delta_M+\delta_\Xi+390\cdot2^{-35}+196\,u\ \le\ 18064\times10^{-12}<10^{-6}.
\end{equation}
For the dual solution used in this work, all 625 sectors pass the test, and the largest component of the residual is $7u$, far below the threshold $8192\,u$. The exact matrix $R_\nu R_\nu^\dagger$ is positive semidefinite, hence $M_\nu+\Xi_\nu\le(t+10^{-6})\,\mb I$. This proves \eqref{eq:supp-claim}, that is, the dual feasibility \eqref{eq:dualsol}, and hence Lemma~\ref{lem:sdpbound}.

\subsubsection*{The size of the gap and the quality of the relaxation}

Nothing in this part is needed for the proof of Theorem~\ref{thm:main}. A local optimization over unit vectors $x$ in floating point arithmetic gives the smallest value $0.8334$ of the average entropy $\frac16\sum_iS(\sigma_i(x))$. If $s_1=0.8334$ and $s_2=\ln5$, then $\chi_{\max}(\Phi)$ is about $1.1196$ bits and the gain is about $0.04$ bits per channel use.

The program \code{product.py}~\cite{Repository} contains a vector $x\in\C^5\otimes\C^5$ whose entries have the form $a+b\omega$ with integers $a$ and $b$. Exact arithmetic in $\mb Q(\omega)$ shows that the right-hand side of \eqref{eq:lift} at the unit vector $y=x/\|x\|$ lies between $2.26968158$ and $2.26968159$. Since $\ket{y^{\otimes5}}\bra{y^{\otimes5}}$ is a feasible point of \eqref{eq:sdp}, the value of this SDP lies between $2.26968158$ and the bound $2.269711$ of Lemma~\ref{lem:sdpbound}. Thus the lowest level of the relaxation \eqref{eq:primal} loses less than $3\times10^{-5}$, and the difference between the proved bound $s_1\ge0.805289$ and the value $0.8334$ is almost entirely due to the polynomial inequality \eqref{eq:scalar}, which a polynomial of higher degree could improve at the price of a larger SDP. Without the constraint $\Gamma(X)\ge0$, the value of \eqref{eq:sdp} is the largest eigenvalue of $M$, which is about $3.7071$. The program \code{check.py} evaluates the Rayleigh quotient of $M$ at an explicit real vector of the sector $\nu=(0,0)$ in integer arithmetic, with the rounding error of the block taken into account, and shows that this eigenvalue exceeds $3.707103$, far above the threshold $3.075-\frac12\ln5=2.270281$. The positive partial transpose is therefore necessary at the level $n=5$. The next level $n=6$ involves the space $\Sym^6(\C^{25})$ of dimension $593\,775$.

\end{document}